\documentclass[11pt]{article}
\usepackage[margin=1in]{geometry}
\usepackage[T1]{fontenc}
\usepackage{lmodern,amsmath,amssymb,amsthm,mathtools,mathrsfs}
\usepackage{etoolbox,microtype,booktabs,tabularx,array,enumitem}
\usepackage{tikz}
\usetikzlibrary{arrows.meta,positioning,calc,fit,decorations.pathreplacing}
\definecolor{articleblue}{RGB}{20,61,108}
\usepackage[breaklinks=true,colorlinks=true,allcolors=articleblue]{hyperref}
\usepackage{bookmark}
\bookmarksetup{depth=3,numbered,open,openlevel=1}
\hypersetup{pdftitle={A Framework for Complex-Valued Holant on Finite Domains and a Dichotomy for a Class of Odd-Arity Signatures},
  pdfauthor={Yuxuan Zhou}, pdfsubject={Counting complexity and tensor networks}}
\setlist{topsep=4pt,itemsep=2.4pt,parsep=1pt,leftmargin=*}
\setlist[enumerate,1]{label=\textup{(\roman*)}}
\allowdisplaybreaks[2]
\theoremstyle{plain}
\newtheorem{mainresult}{Theorem}

\newtheorem{theorem}{Theorem}[section]
\newtheorem*{theorem*}{Main Theorem}
\newtheorem{lemma}[theorem]{Lemma}
\newtheorem{prop}[theorem]{Proposition}
\newtheorem{cor}[theorem]{Corollary}
\theoremstyle{definition}
\newtheorem{definition}[theorem]{Definition}
\newtheorem{example}[theorem]{Example}
\newtheorem{problem}{Open Problem}
\theoremstyle{remark}

\newcommand{\F}{\mathcal F}
\newcommand{\G}{\mathcal G}

\newcommand{\C}{\mathbb C}
\newcommand{\R}{\mathbb R}
\newcommand{\Q}{\mathbb Q}
\newcommand{\Z}{\mathbb Z}

\newcommand{\FF}{\mathbb F}
\newcommand{\alg}{\overline{\mathbb Q}}
\newcommand{\Fp}{\mathbb F_p}
\newcommand{\Fq}{\mathbb F_q}

\newcommand{\T}{\mathsf T}
\newcommand{\FP}{\mathsf{FP}}
\newcommand{\sharpP}{\#\mathsf P}
\newcommand{\eT}{\equiv_{\mathrm T}}
\newcommand{\lT}{\leq_{\mathrm T}}

\newcommand{\eq}[1]{\mathrm{EQ}_{#1}}

\DeclareMathOperator{\Hol}{Holant}
\DeclareMathOperator{\CSP}{\#CSP}
\DeclareMathOperator{\Span}{span}

\DeclareMathOperator{\im}{im}
\DeclareMathOperator{\rank}{rank}
\DeclareMathOperator{\diag}{diag}
\DeclareMathOperator{\tr}{tr}
\DeclareMathOperator{\Tr}{Tr}
\DeclareMathOperator{\Hom}{Hom}
\DeclareMathOperator{\End}{End}
\DeclareMathOperator{\GL}{GL}
\DeclareMathOperator{\PGL}{PGL}
\DeclareMathOperator{\SL}{SL}
\DeclareMathOperator{\Mat}{Mat}
\DeclareMathOperator{\SO}{SO}
\DeclareMathOperator{\Stab}{Stab}
\newcommand{\ra}[1]{\renewcommand{\arraystretch}{#1}}

\newcommand{\Lsp}{\mathscr L}
\newcommand{\Rsp}{\mathscr R}
\newcommand{\Qsp}{\mathscr Q}
\newcommand{\Nsp}{\mathscr N}

\newcommand{\matt}[1]{\begin{pmatrix}#1\end{pmatrix}}

\DeclareMathOperator{\cl}{cl}
\DeclareMathOperator{\Jac}{Jac}

\newcommand{\one}{\mathbf 1}
\newcommand{\TT}{\mathcal T}
\newcolumntype{Y}{>{\raggedright\arraybackslash}X}
\newcolumntype{P}[1]{>{\raggedright\arraybackslash}p{#1}}

\newcommand{\tagcase}[1]{\textup{\textbf{#1}}}
\newcommand{\OO}{\mathrm O}

\newcommand{\hh}{\mathbf H}
\renewcommand{\ggg}{\mathbf G}
\newcommand{\mh}{\mathscr M}

\newcommand{\proofat}[1]{\par\smallskip\noindent
\hyperref[#1]{\textit{Proof in Section~\ref*{#1}, page~\pageref*{#1}.}}\par\smallskip}

\title{A Framework for Complex-Valued Holant on Finite~Domains and~a~Dichotomy for a Class of Odd-Arity~Signatures}
\author{Yuxuan Zhou\thanks{Key Laboratory of System Software (Chinese Academy of Sciences), Beijing, China}\textsuperscript{\phantom{\ensuremath{\ast}},\,}\thanks{State Key Laboratory of Computer Science, Institute of Software, Chinese Academy of Sciences, Beijing, China}\textsuperscript{\phantom{\ensuremath{\dagger}},\,}\thanks{University of Chinese Academy of Sciences, Beijing 100080, China}\textsuperscript{\phantom{\ensuremath{\ddagger}}}\\
  \href{mailto:zhouyx@ios.ac.cn}{\texttt{zhouyx@ios.ac.cn}}}
\date{}

\begin{document}
\maketitle
\begin{abstract}
We extend Xia's Boolean Holant framework to complex algebraic signatures on arbitrary finite domains. We classify ordinary gadgets by their binary matrices and the first even arity at which pairing fails.

For odd arities we study pinning and prove a decomposition lemma. For a closed even model we compute the minimum positive binary rank under interpolation. Infinite projective order forces a rank drop. For any fixed list of square matrices of size $n$, including singular matrices, interpolation at $r$ sites uses words of length $O(r^{n-1})$. A minimum image carries a finite projective group, and we decide whether all wires can be transmitted through that image. At full rank, arity four detects finiteness of directions at every fixed arity.

We obtain a dichotomy when a triangle of ternary gadgets realizes copying. In this class noncommuting normalized slices imply hardness. A second dichotomy covers four-ary equality with a common scalar power for diagonal binaries.
\end{abstract}

\begingroup
\setcounter{tocdepth}{1}
\makeatletter
\patchcmd{\l@section}{1.0em}{.23em}{}{}
\makeatother
\small
\tableofcontents
\endgroup
\clearpage

\section{Introduction}\label{sec:intro}

A Holant problem assigns states to edges, multiplies the local weights at all vertices and sums over the edge assignments. Given a finite set of complex algebraic signatures on $d$ states, we study the signatures obtainable by wiring copies together. We call such outputs \emph{ordinary} and identify nonzero scalar multiples as one \emph{direction}.

On two states Xia \cite[Theorem~2.2 and Lemma~2.7]{Xia4} separates alphabets containing a nonzero odd-arity signature \cite{MWXZ} from even alphabets. A nonzero singular binary matrix has rank one and supplies a unary. An invertible matrix of infinite projective order gives rank one by interpolation. The remaining directions form a finite group.

\phantomsection\label{sec:route}

On larger domains the rank can stop between $1$ and $d$. Powers of $\diag(1,1,2,2)$ distinguish two planes and act as scalars within each. A reduction to one plane must still account for assignments using both. We therefore distinguish the rank attainable on one edge from the dimension needed to evaluate a whole graph.

\subsection{Main results}\label{sec:contributions}

Reductions are polynomial-time Turing reductions. A model is \emph{closed} if its complex orthogonal orbit is closed. Every model has a closed representative with the same graph values (Theorem~\ref{th:orbit}).

\begin{mainresult}[Parity and decomposition]\label{main:odd}
Pairing odd labels preserves all even outputs, their minimum vertex costs (two per pair), closedness and evaluation complexity.

From an ordinary nonzero product $f\otimes g$ we can adjoin at least one factor, hence a unary from a rank-one binary. We can adjoin both on a closed model or for real factors with equality edges.
\end{mainresult}
\begin{proof}
Apply Lemma~\ref{lem:odd} for pairing, Theorem~\ref{th:pad} for extraction by balancing counts and Theorem~\ref{th:saturation} for joint extraction on a closed orbit.
\end{proof}

\begin{mainresult}[Rank reduction and domain induction]\label{main:rank}
For a closed even model we can compute the minimum positive binary rank $r$ under diagrams and successive word interpolations. An infinite-order projective unit forces $r\le\lfloor d/2\rfloor$. Rank one gives a unary on the same states. For $1<r<d$ a minimum image carries a finite projective group. If a bundle of wires passes invertibly through copies of that image, evaluation reduces in both directions to $r$ states, allowing directed edges.

On connected graphs with a vertex of degree at least three, the values determine a unique multiset of closed indecomposable models of least total dimension, up to isometry. Evaluation is equivalent to evaluating the distinct summands. Each is smaller unless one copy uses all states. On connected transfers containing such a vertex, the nonzero spectra combine by multiset union.
\end{mainresult}

\begin{proof}
Theorem~\ref{th:finitedescent} gives the rank and group, Corollary~\ref{cor:oddexit} the rank-one case and Theorem~\ref{th:cutreturn} the return test. Close $j$ copies of a connected branching transfer $T$ in a cycle. Theorem~\ref{th:traceinduction} gives the summands and $\tr(T^j)=\sum_i m_i\tr(T_i^j)$ for every $j\ge1$. Power sums determine the nonzero spectrum with multiplicity.
\end{proof}

Call these summands \emph{active}. Even the entire binary group can agree for problems of different complexities (Theorem~\ref{th:hidden}). The next test uses two wires.

\begin{mainresult}[Finite projective groups]\label{main:group}
At $r=d$ the binary directions form a finite transpose-closed group. Its determinant-one lift has a transpose-stable abelian normal subgroup of index bounded in $d$. The group permutes the character spaces. For an irreducible action, one orthogonal change gives every nonzero ordinary output uniform one-position marginals.

Finiteness of ordinary directions at every fixed arity is equivalent to finiteness at arity four, or to all nonzero eigenvalue ratios of every two-wire transfer being roots of unity. With a nonzero branching label, any one active summand suffices for the test. On failure one connected quaternary gadget has infinitely many projective powers in every summand. On rescaled connected binary outputs, restriction determines the trace exactly when the projective action remains faithful. In that case the two evaluations are Turing equivalent.
\end{mainresult}

Theorems~\ref{th:oddcopy} and~\ref{th:copyflat} give dichotomies from a triangle of ternary signatures that copies a variable and from four-ary equality with a restriction on diagonal binaries, respectively. Section~\ref{sec:basis} extends the Pauli method of \cite{Zhou}. Section~\ref{sec:real} uses trace separation for realification.

\section{The classification framework}\label{sec:class}

\subsection{Signatures and gadgets}\label{sec:model}\label{sec:domain}

Let $D$ have $d\ge1$ states, $K=\alg\subset\C$ and $V=K^D$. For arithmetic on states take $D=\Fq$, $q=p^a$ a prime power. A finite alphabet $\F=(f_\lambda)$ assigns signatures $f_\lambda:D^{k_\lambda}\to K$ to vertices of a multigraph $\Gamma$. Order the incident ends, counting loops twice. The problem $\Hol_{d,K}(\F)$ evaluates
\begin{equation}\label{eq:model}
  Z_\F(\Gamma)=\sum_{\sigma:E(\Gamma)\to D}
                \prod_{v\in V(\Gamma)} f_{\lambda(v)}(\sigma|_v).
\end{equation}
An isolated vertex contributes its scalar, a bare circle $d$. We keep zero labels. Weights have characteristic zero. Over a fixed number field, clearing denominators and bounding all embeddings gives polynomial output size. With arbitrary free unaries we count field operations. Each finite hardness witness uses a fixed extension.

A cut $I\mid J$ gives a $d^{|I|}\times d^{|J|}$ signature matrix $M_{I\mid J}(f)=(f(x))_{x_I,x_J}$. Test all cuts unless specified. For example, $\one[x_1=x_2]\one[x_3=x_4]$ has ranks $1,d^2$ on $12\mid34,13\mid24$.

For $\Hol_{V,B}$ each edge with end states $i,j$ has weight $B_{ij}$ for a nondegenerate symmetric form $B$, usually $I$. Bare wires and pairings of covariant labels use $B^{-1}$.

\begin{definition}[Gadgets]\label{def:actual}
A gadget sums over internal states and leaves ordered free ends. Its outputs, including wires, form $\langle\F\rangle_B$. At arity $k$ write $\mathcal R_k$ for outputs up to known nonzero scaling and $\mathcal L_k=\Span_K\mathcal R_k$. Include zero in direction tables.
\end{definition}

\begin{definition}[Substitution]\label{def:equiv}
Write $\equiv_Z$ for agreement on all closed graphs, and $\lT,\eT$ for polynomial-time Turing reduction and equivalence. A list $L$ is \emph{query-available} if $\Hol(\F\cup L)\lT\Hol(\F)$ jointly. A projection reduction realizes contractions on a smaller space with a specified pairing. Equivalence requires the reverse reduction.
\end{definition}

\begin{lemma}[Holography and replacement {\cite{Valiant08,Xia10,CCbook,Xia4}}]\label{lem:gauge}
For invertible $P$, $\widehat f=(P^{-1})^{\otimes k}f$ and $\widehat B=P^\T BP$ preserve values and conjugate binary $T_f=fB$ to $P^{-1}T_fP$. Adjoining finitely many gadgets or rescaling by units gives Turing equivalence. At $b$ sites a sum of $s$ rescaled gadgets needs at most $s^b$ queries.
\end{lemma}
\begin{proof}
Cancel $P,P^{-1}$ at every port. Sum internal variables first, correct factors by label counts and expand sums by multilinearity.
\end{proof}

\subsection{Odd arity, pinning and pairing}\label{sec:odd}

On two states one can obtain pins or weighted odd equality in suitable coordinates \cite[Lemma~40, Theorems~29--30]{MWXZ}. Several three-state dichotomies allow all unaries \cite{CLX3,CIreal,CIcomplex}. Here the alphabet supplies the unaries.

The pin $\delta_a(x)=\one[x=a]$ selects the slice $T_a=T(\cdot,\cdot,a)$ of a ternary signature. Attaching $u$ gives $\sum_a u(a)T_a$. For $\eq3$ the slices have rank one, yet closing a loop produces the all-ones unary and hence an invertible slice (Section~\ref{sec:oddcycle}).

Cut an edge to expose $X$. Pins on $S\subset D$ read its restriction $\sum_{a\in S}\delta_a^\T X\delta_a=\tr(P_S X)$ for $P_S=\sum_{a\in S}\delta_a\delta_a^\T$. More generally, for available columns $U$ with $G=U^\T U$ invertible, two unaries read each entry of $U^\T XU$, even for isotropic columns. Thus we can compute $\tr(UG^{-1}U^\T X)=\tr(G^{-1}U^\T XU)$.

Expanding $m$ restrictions can cost $|S|^m$ queries. With $P_S+\lambda(I-P_S)$ of infinite projective order, chains of lengths $1,\ldots,m+1$ sample the common substitution of degree at most $m$ at $\lambda^j$. Its constant term restricts every mark. If all mixed tuples vanish, Theorem~\ref{th:split} separates the two problems even with odd labels.

\begin{lemma}[Odd pairing]\label{lem:odd}
Omit scalars, retain even labels and replace odd labels by all indexed pairs $f\otimes g$, including $f=g$. For any fixed pairing form this alphabet $\F^{(2)}$ preserves ordinary even outputs and minimum vertex costs, charging two per pair. Evaluation is equivalent by linear-size reductions, and closedness is preserved.
\end{lemma}
\begin{proof}
At an even boundary the degree sum forces an even number of odd vertices. Pair them arbitrarily, concatenating their port lists. Internal edges become loops. Splitting reverses the operation.

Pairing is equivariant, with fibres given by the simultaneous signs $\pm I$. For convergent paired transforms, $\|f\otimes f\|=\|f\|^2$ bounds every odd transform. Taking a convergent subsequence proves closedness in one direction. The fibre description gives the converse.
\end{proof}

Pairing retains $u\otimes u$ even for isotropic $u$. Theorem~\ref{th:pad} recovers a unary from rank one. For direct extraction let $A$ be the ordinary binary span.

\begin{lemma}[Unary extraction]\label{lem:oddcontraction}
For a pairing $m$ of all but one position of $f$ in equality coordinates, some ordinary binary closures give a nonzero unary exactly when the following map is nonzero on $A^s$,
\[
 \partial_m f(C_1,\ldots,C_s)_x
  =\sum_{\mathbf i,\mathbf j}
       f(x,i_1,j_1,\ldots,i_s,j_s)\prod_{\nu=1}^s(C_\nu)_{i_\nu j_\nu}.
\]
Full $A$ suffices for every nonzero odd $f$. On a closed representative $z$ some unary survives iff $V^{\Stab(z)}\ne0$.
\end{lemma}
\begin{proof}
Expand each $C_i$ in a basis of ordinary binaries. By multilinearity a nonzero value has a nonzero summand, hence an ordinary witness. If $A=\End V$, choose matrix units selecting the paired indices of any nonzero entry of $f$. At one port Theorem~\ref{th:fixer} identifies the unary span with the fixed space.
\end{proof}

Orthogonal nonisotropic unaries become pins by rescaling and completing an orthonormal basis. The three-state volume tensor has $\SO_3$ symmetry, hence zero unaries and scalar binaries.

\phantomsection\label{sec:oddternary}

Test up to the arity of a nonzero odd input by Theorem~\ref{th:identity} to find the least odd arity. It can exceed one. For $r\ge3$ dividing $k>0$ lift a nonzero $k$-ary $T$ to $K^2\otimes W$ by interleaving
\[
          \widehat T=(v_+^{\otimes k}+v_-^{\otimes k})\otimes T,
             \qquad v_\pm=(1,\pm i)^\T/\sqrt2 .
\]
The real sign tensor has rank two on every proper cut. Equal signs pair to zero and opposite signs to one. A connected closed component with vertices thus gives twice its old value if bipartite and zero otherwise. A unary would give bipartition degree sums differing by one modulo $r$. Extend by zero and count bare circles separately.

To ensure bipartiteness, subdivide data edges by padded identities. Use $e^\T e=1$ for padding. The two sides have equal data counts, so their padding counts agree modulo $r$. Equalize with $e^{\otimes r}$ vertices, pair across, lift and divide by two per component.

\begin{theorem}[Odd presentation]\label{th:oddencoding}
For odd prime $p$, every finite alphabet of nonzero positive even arities on $d$ states has an equivalent indecomposable-label presentation on every $\FF_{p^b}$ with $p^b\ge2d+2$. Arities are $p\bmod 2p$. Input self-loops and all unary gadgets vanish. Both reductions have linear size and preserve reality.
\end{theorem}
\begin{proof}
Use $W=K^d\oplus Ke$, $r=p$. Pad each label and the data identity by the unique $1\le t<2p$ giving arity $p\bmod 2p$. Lift padding vertices too. For $p=3$ a four-port vertex with two loops needs five pads and its two identities one each. A padding triple balances them. Conversely check bipartiteness, reject data meeting padding, discard padding and suppress identities, counting $d$ per data circle.
\end{proof}

\begin{theorem}[Ordered ternaries and higher arities]\label{th:cubicuniversal}
For any $r\ge3$ and finite algebraic alphabet of maximum arity at most $k\ge1$ on $d$ states set $m=\lceil k/r\rceil$. Every field of size $q\ge2(d^m+d^{m-1})$ admits an equivalent alphabet of indecomposable ordered $r$-ary tables with vanishing loops and unaries, by linear-size reductions preserving real weights.
\end{theorem}
\begin{proof}
Pack a word $x$ of length at most $m$ in $W=V^{\otimes m}\oplus V^{\otimes(m-1)}$ by appending as many $d^{-1/2}\sum_a e_a\otimes e_a$ to $e_x$ as fit. Call this $u_x$ and put $e=u_\emptyset$. Opposite parities pair to zero. Otherwise match the common prefix and cap excess letters in consecutive equal pairs at weight $d^{-1/2}$ each.

Handle zeros and scalars directly. Divide each tuple into $r$ consecutive pieces of lengths differing by at most one. Use
\[
 T_f=\sum_x f(x)\bigotimes_{\ell=1}^r u_{x^{(\ell)}},\qquad
 S_j=\sum_{|x|=j}u_x\otimes u_{x_1}\otimes u_{x_2\ldots x_j}
                         \otimes e^{\otimes(r-3)}
\]
for $2\le j\le m$. Lift with padded $I_W$ and $e^{\otimes r}$. Peel letters from $T_f$ by $S_j$ with matching lengths. Conversely after the sign test suppress identities, counting $\dim W$ per closed path. Expand by the cap rule. Each $S_j$ joins corresponding letters, leaving original orders and $d$ per data circle.
\end{proof}

In particular, ordered ternaries over binary extensions suffice. Problem~\ref{op:odd} concerns fixed size.

\subsection{The ordinary classification}\label{sec:binarymain}\label{sec:partition}\label{sec:binary}

Pair odd labels by Lemma~\ref{lem:odd}. We classify ordinary outputs, before factor extraction or interpolation, by their binary matrices and the first even arity at which pairing fails.

Flatten $t$ outputs against $t$ inputs and multiply on the right by $B_t=B^{\otimes t}$. Write $\Rsp(t,t)$ for the resulting transfers up to scaling. Joining multiplies, closing takes trace and reversing sends $X$ to $B_t^{-1}X^\T B_t=X^\dagger$. Put
\[
 S_t=\{[X]:0\ne X\in\Rsp(t,t)\}\cup\{0\},\qquad
 A_t=\Span_K\Rsp(t,t),\qquad S=S_1,\quad A=A_1 .
\]

For $n=d^t$ let $\mathscr U_t$ be the ordinary invertible monoid, $G_t^{\rm ord}$ its projective image. With $\cl$ denoting Zariski closure put
\[
   \widetilde G_t=\cl_{\GL_n}\langle K^\times I,\mathscr U_t\rangle,
   \qquad \ggg_t=\widetilde G_t/K^\times I,\qquad
   \mh_t=\cl_{\Mat_n}\widetilde G_t .
\]
The cone $\mh_t$ is closed under products and reversal. Finite lists in it are jointly query-available by Theorem~\ref{th:wordspan}.

\begin{definition}[Pairing]\label{def:upper}
A nonzero tensor is indecomposable if every proper nonempty cut has rank above one. Call such triples and quadruples genuine. Write $3+1$ for a genuine triple times a unary. Let $\TT_d$ consist of zero and products of disjoint factors of arity at most two. At even arity group singletons in pairs. Let $b$ be the least even arity of an ordinary output outside $\TT_d$, or $\infty$.
\end{definition}

\begin{theorem}[Classification by ordinary gadgets]\label{th:classification}
Each finite alphabet belongs to exactly one of sixteen classes. Its binaries determine the row, its first failure of pairing and its quaternaries the column.
\begin{center}
\begin{tabular}{@{}lcc@{}}
\toprule
Binaries & $\dim\ggg_1=0$ & $\dim\ggg_1>0$\\
\midrule
All in $\mh_1$ & \tagcase{F0} & \tagcase{I0}\\
Some outside & \tagcase{F1} & \tagcase{I1}\\
\bottomrule
\end{tabular}\qquad
\begin{tabular}{@{}lll@{}}
\toprule
 & $b$ & Arity four\\
\midrule
\tagcase{P} & $\infty$ & All paired\\
\tagcase{Q} & $4$ & Some genuine\\
\tagcase{T} & $4$ & All split, some $3+1$\\
\tagcase{H} & $6\le b<\infty$ & All paired\\
\bottomrule
\end{tabular}
\end{center}
Rows $\mathrm F$ have finitely many invertible directions. Rows $\mathrm I$ contain an infinite-order direction. Every binary outside $\mh_1$ is nonzero and singular. Column \tagcase{P} is in $\FP$.

Both tests are effective and basis invariant with the form transported. The row test extends to any fixed width.
\end{theorem}
\begin{proof}
Theorems~\ref{th:unit} and~\ref{th:identity} decide the row. The cone contains zero and all ordinary invertibles, and in the finite case consists of lines through invertibles.

If every label after pairing is in $\TT_d$, paths and cycles evaluate by matrix products and traces. Otherwise an offending label bounds $b$. Test cut minors up to that bound by Theorem~\ref{th:identity}. The only split outside $\TT_d$ at arity four is $3+1$. Coordinate changes preserve cut ranks and conjugate transfers.
\end{proof}

Class \tagcase{F0,Q} contains both easy and hard problems (Theorem~\ref{th:hidden}). In \tagcase{I0} a singular limit may require interpolation (Example~\ref{ex:oddconic}).

\subsection{Reduction of the state space}\label{sec:rankclassification}

Pair odd vertices and evaluate cycles by matrix products. Theorem~\ref{th:traceinduction} reduces the other components to smaller active models unless one summand uses all states.

On each closed even model with $d>1$ compute the least positive binary rank $r$ under gadgets and repeated word interpolation (Theorem~\ref{th:wordspan}).

\begin{center}
\begin{tabularx}{\linewidth}{@{}llY@{}}
\toprule
Rank & Minimum image & Next step\\
\midrule
$r=1$ & Two unary factors & Extract both on the same states (Section~\ref{sec:odd}).\\
$1<r<d$ & A finite group & Test for a full return to reduce to $r$ states. Otherwise retain interactions between images (Section~\ref{sec:cutstate}).\\
$r=d$ & Row \tagcase{F0} & Test pairing and the two-wire spectrum (Section~\ref{sec:fixedarity}).\\
\bottomrule
\end{tabularx}
\end{center}

Infinitely many invertible directions force $r\le\lfloor d/2\rfloor$ by Theorems~\ref{th:unit} and~\ref{th:finitedescent}, giving a unary for $d\le3$. On four states the planes can interact (Example~\ref{ex:twoplanes}). A hard restriction suffices for hardness. Induction needs the full value.

Changing a finite field presentation permutes states. More generally, pulling all labels back by $\pi:D\to D'$ with constant fibre size $h$ multiplies \eqref{eq:model} by $h^{|E(\Gamma)|}$, $h$ choices per edge. This includes $x\mapsto\Tr_{L/E}(cx)$ for $c\ne0$ and $L=E[t]/(p)$ with $p$ irreducible, by nondegeneracy of the field trace \cite{finitefields}.

\section{Binary actions and higher arities}\label{sec:actions}
\subsection{Binary projection and Xia's framework}\label{sec:projection}

Every finitely generated transpose-closed projective matrix monoid with zero occurs. Take its generators as binary labels. A two-ended diagram consists of a path multiplying generators and transposes, with detached cycles contributing scalars. For form $B$ use $TB^{-1}$ for generator $T$ and closure under $\dagger$.

For Xia's Boolean group after extraction \cite[Theorem~2.2 and Lemma~2.7]{Xia4}, $[T]\mapsto\{\pm T/\sqrt{\det T}\}$ respects products and transpose. Section~\ref{sec:factor} treats extraction separately.

\subsection{Transposition closure and normal forms}\label{sec:transpose}\label{sec:finite}

For finite $G$ lift to $L\le\SL_d(K)$ with kernel $\mu_d I$. The lift admits $X\mapsto B^{-1}X^{-\T}B$. In equality coordinates basis changes are orthogonal. Reversal pairs directions or fixes them up to sign, including singular ones.

\begin{prop}[Order two]\label{prop:c2}
For $G=C_2$ normalize $J^2=I$ on the nontrivial line. Up to sign and basis there are two forms, both realized by $JB^{-1}$. For $J^\dagger=J$ use $B=I$, $J=\diag(I_r,-I_{d-r})$, $1\le r\le d/2$. For $J^\dagger=-J$ use $d=2r$ and
\[
       B=\matt{0&I_r\\I_r&0},\qquad J=\diag(I_r,-I_r).
\]
\end{prop}
\begin{proof}
Reversal fixes the line. Eigenvectors of signs $\alpha,\beta$ satisfy $(\alpha\mp\beta)B(x,y)=0$. Thus the eigenspaces admit orthonormal bases or dual isotropic bases, respectively. Paths in $J$ realize the two lines. For $d=2$ these are Zhou's normal and isotropic cases \cite[Lemma~18 and Theorem~19]{Zhou}.
\end{proof}

For a cyclic group of order $m$ normalize the generator by $J^m=I$. Then
\[
     J^\dagger=\xi J^u,\qquad u^2\equiv1\pmod m,\qquad
     \xi^m=\xi^{1+u}=1.
\]
Match eigenspaces $\beta,\xi\beta^u$ of equal multiplicity. Symmetric nondegenerate forms on fixed spaces and perfect pairings on exchanged ones suffice, up to changing generator and root scalar. In \tagcase{F0} Maschke gives a semisimple image of $K[L]$ \cite{Serre}. In \tagcase{F1} singular maps can add blocks or a radical.

\begin{example}[An infinite even language]\label{ex:oddconic}
On $\FF_3$ with equality wires take $\eq4$, $D=\diag(1,2,4)$ and $D^{-1}$. A component contributes $1+2^j+4^j$ for excess $j$ of $D$ over $D^{-1}$. Thus evaluation is in $\FP$. By parity both free ends of a binary gadget lie together, giving exactly the directions of $D^j$. They span all diagonals and satisfy $z_0z_2=z_1^2$. Closing against $I,D,D^2$ spans all linear forms, hence two independent closures span all quadratics. The identity fails at $\diag(0,1,0)$, precluding simultaneous linear reconstruction there. For $n$ marks the rank is $2n+1$ versus $\binom{n+2}{2}$ by Theorem~\ref{th:chainrank}.
\end{example}

\subsection{Problems with the same binary directions}\label{sec:hidden}\label{sec:highoutline}

Let $J$ be the all-ones matrix. For $F_M(a,b,c,e)=\one[a=b]\one[c=e]M_{ac}$ the two-wire transfer across $13\mid24$ is diagonal with entries $M_{ac}$. Its powers have one direction for $M=I$ and infinitely many for $M=I+J$.

\begin{theorem}[Hardness hidden from one wire]\label{th:hidden}
For $d\ge2$ both $\{F_I\}$ and $\{F_{I+J}\}$ have binary table $\{0,[I]\}$ and column \tagcase{Q}. The first is in $\FP$. The second is $\sharpP$-hard even when two permutations join ports $1$ to $2$ and $3$ to $4$, respectively.
\end{theorem}
\begin{proof}
Following the prescribed pairs gives circuits and, with two free ends, one path between them. Its colour is constant. Colour symmetry makes the binary a scalar identity. For $M=I$ all colours in a connected component agree, giving $d$ choices. Single ranks and rank across $12\mid34$ are $d$. Other balanced ranks count nonzero entries.

For $I+J$ put one copy on each edge of a bipartite graph. Join first pairs cyclically at left vertices and second pairs at right vertices. Each circuit carries one colour, realizing the matrix CSP. Subdividing arbitrary graphs once \cite[Lemma~3]{CC} gives $(I+J)^2=I+(d+2)J$, positive of rank $d$, hence hard by Bulatov--Grohe \cite[Theorem~2]{CC}. Isolates give $d$.
\end{proof}

\begin{theorem}[Prescribed binary monoid]\label{th:prescribe}
Let $q=rs$, $s\ge2$ and $S_X$ be any finitely generated transpose-closed projective matrix monoid on $X=K^r$ with zero and identity. On $\Fq$ both easy and hard languages in \tagcase{Q} realize exactly
\[
              S=\{[T\otimes I_s]:[T]\in S_X,\ T\ne0\}\cup\{0\}.
\]
For $r\ge2$ the same table realizes \tagcase{P}, \tagcase{T} and \tagcase{H} with arbitrary even $b\ge6$ in the last.
\end{theorem}
\begin{proof}
Take binary generators tensored with $I_s$. Add two identity pairs on $X$ interleaved with either circuit tensor on $s$ states. Ranks and values multiply. The $X$ side gives binary paths and cycles, the other gives scalar binaries. For hardness omit binary labels and divide by $r$ per $X$ cycle.

Generators alone give \tagcase{P}. Set $u=(1,i,0,\ldots)^\T$, $a=e_1\otimes u$, $b'=e_2\otimes u$, $h_j=a^{\otimes j}+(b')^{\otimes j}$. Add $a\otimes h_3$ for \tagcase{T} or $h_n$ for \tagcase{H}. Every added port must reach the boundary since $u^\T u=0$. The separate singleton stays separate, each $h_j$ has every proper rank two and closed values reduce to binary cycles or zero.
\end{proof}

\begin{prop}[Examples on the same field]\label{prop:sixteen}
On $\FF_4$ we can fix all binary directions in each row, realize all four columns in $\FP$ and also realize column \tagcase{Q} with $\sharpP$-hard evaluation.
\end{prop}
\begin{proof}
Use Theorem~\ref{th:prescribe} with $r=s=2$ and Table~\ref{tab:classes}, $D=\diag(2,1)$. Matrix units force singularity. $E_{11}$ escapes the scalar line and $E_{12}$ the diagonal cone.
\end{proof}

\begin{table}[ht]
\centering
\small\ra{1.17}
\begin{tabularx}{\linewidth}{@{}lYlcccc@{}}
\toprule
Row & One-wire action & Generators on $X$ & \tagcase{P} & \tagcase{T} & \tagcase{H} & \tagcase{Q}\\
\midrule
\tagcase{F0} & Finite, all in $\mh_1$   & None           & $\FP$ & $\FP$ & $\FP$ & mixed\\
\tagcase{F1} & Finite, some outside     & $E_{11}$       & $\FP$ & $\FP$ & $\FP$ & mixed\\
\tagcase{I0} & Infinite, all in $\mh_1$ & $D$            & $\FP$ & $\FP$ & $\FP$ & mixed\\
\tagcase{I1} & Infinite, some outside   & $D,E_{12}$     & $\FP$ & $\FP$ & $\FP$ & mixed\\
\bottomrule
\end{tabularx}
\caption{Examples on four states with identical binary tables within each row. Mixed means both $\FP$ and $\sharpP$-hard examples.}\label{tab:classes}
\end{table}

\subsection{A test on two wires}

For the preceding $F_{I+J}$ the eigenvalues $2,1$ have multiplicities $d,d(d-1)$. Thus $L_m$ below equals $d^2(d-1)2^m(2^m-1)^2$, while $L_m(F_I)=0$ in the same flattening.

\begin{prop}[Stable spectra]\label{prop:spectralcut}
At fixed width $t$, $n=d^t$, every ordinary transfer has only torsion nonzero eigenvalue ratios iff some common $m\ge1$ gives
\begin{equation}\label{eq:spectralcut}
       L_m(A)=\tr(A^m)\tr(A^{3m})-\tr(A^{2m})^2=0 
\end{equation}
for every transfer. This decidably tests projective torsion of the semisimple action on nonzero stable images.
\end{prop}
\begin{proof}
For coefficient field degree $b_0$ ratios have degree at most $n^2b_0$. Take the lcm of orders $h$ with $\varphi(h)\le n^2b_0$, finite since $2\varphi(h)^2\ge h$. Torsion makes all nonzero powered eigenvalues equal.

Conversely for any working $m$, list nonzero eigenvalues $z_i$ of $A^m$ with multiplicity. Apply the test to every power of $A$ to obtain
\[
       \sum_{i<j}(z_i z_j)^u(z_i^u-z_j^u)^2=0\qquad(u\ge1).
\]
By Vandermonde each equal-base coefficient sum vanishes. Map free generators of $\langle z_i\rangle$ to distinct primes and torsion to one. The identity persists. Nonnegativity forces equal images, hence torsion ratios. Use Theorem~\ref{th:identity} at the effective exponent.
\end{proof}

At width two this tests finiteness at every fixed arity on closed models in \tagcase{F0} (Theorem~\ref{th:arityfinite}).

\section{Interpolation and reduction}\label{sec:methods}

A diagram basis tests linear identities. For $s$ simultaneous substitutions we need a span of $s$th powers (Example~\ref{ex:oddconic}).

\subsection{Diagram spans and polynomial identities}\label{sec:computation}\label{sec:identities}
Choose equality coordinates over $K=\alg$. Let $G=\OO(V)$ act on the input $z=(f_\lambda)_\lambda\in W=\bigoplus_\lambda V^{\otimes k_\lambda}$ and output space $U=V^{\otimes k}$. Write $\Lsp_k(z)$ for the diagram span at $k$ ports.

\begin{lemma}[Diagrams and covariants]\label{lem:covariant}
The space $\Lsp_k(z)$ is the set of values $P(z)$ of $G$-equivariant polynomial maps $P:W\to U$.
\end{lemma}
\begin{proof}
Internal actions cancel. Conversely polarize and identify duals by the form. The orthogonal first fundamental theorem \cite{Weyl,Brauer,DR} spans the invariant tensor by pairings, precisely the allowed wirings.
\end{proof}

The proof uses crossings. On planar graphs even deciding tractability for three-state zero-one weights is undecidable unless $\FP=\sharpP$ \cite[Theorems A and B]{WhistlerPlane}.

\begin{theorem}[Diagram span]\label{th:span}
Let $A_z\subseteq K[G]$ be generated by the coordinates of $gz$, and $\rho_U$ the output action. Then
\begin{equation}\label{eq:span}
       \Lsp_k(z)=
       \{u\in U:\text{every coordinate of }\rho_U(g)u
                                  \text{ belongs to }A_z\}.
\end{equation}
One can compute a diagram basis, also for any prescribed connectivity partition of the ports.
\end{theorem}
\begin{proof}
Equivariance gives necessity. Conversely write $Q(gz)=\rho_U(g)u$ polynomially. The translates $\rho_U(h)Q(h^{-1}x)$ agree on the orbit. Apply Reynolds averaging \cite{Weyl,DK} and Lemma~\ref{lem:covariant}. To compute the space reduce $X^{\otimes k}u$ modulo $X\in G,Y=Xz$, eliminating $X$ first \cite{CLO}. Terms retaining $X$ must vanish.

For a uniform list compute multihomogeneous generators of $K[W\oplus U^\vee]^G$ \cite{DK,DKalgo}. A monomial linear in the last variable uses one generator linear there and scalar factors. List its wirings and select independent evaluations.

For $k>0$ use $k$ disjoint colour copies, scaling nullaries by $k$. Colour each part of $\pi$ differently. The slice gives the original output times $k$ per closed component if connectivity refines $\pi$, zero otherwise. Subtract strict refinements on the same list. At two ports this is $Y_{00}-Y_{01}$ up to closed factors.
\end{proof}

A lone isotropic $v$ spans $Kv$ at one port although every closure involving it vanishes.

\begin{theorem}[Identity test]\label{th:identity}
One can decide homogeneous equations and finite unions of homogeneous algebraic conditions on all ordinary outputs at a fixed boundary, including prescribed connectivity, with counterexamples on failure.
\end{theorem}
\begin{proof}
Group $s$ independent copies by port, using one state of weight one for $s=0$. Each copy sums over its own internal edge assignments, so
\begin{equation}\label{eq:replica}
        C(z^{\boxtimes s})=C(z)^{\otimes s}.
\end{equation}
A degree-$s$ equation is linear there. Test a basis from Theorem~\ref{th:span}. For unions multiply one equation from each family.
\end{proof}

\begin{cor}[Boundary data]\label{cor:identity}
One can compute maximum cut ranks, test simultaneous homogeneous nonvanishing, detect indecomposables and test universal pairing or prescribed factorizations. One can test a finite list of directions for containment of all outputs, returning the exact sublist and witnesses on success, and compute all identities at fixed degree.
\end{cor}
\begin{proof}
Use minors for cuts, products for simultaneous tests and the annihilator of \eqref{eq:replica} for identities. Test a union of lines, deleting one at a time. The empty list represents $\{0\}$.
\end{proof}

\subsection{Simultaneous interpolation}\label{sec:words}

Use $n=d^t$ as in Section~\ref{sec:binary}. For group bounds see \cite[Theorem 11, Corollary 12 and Section~7.1]{Nosan}.

\begin{lemma}[Products of powers]\label{lem:wordfamilies}
Let $S\subseteq\GL_n(K_0)$ be a monoid over a finitely generated subfield of $\C$. Its Zariski closure $G$ in $\GL_n$ is a group. It has a dense set of words $BA_1^{u_1}\cdots A_l^{u_l}$ with $l\le n^2$, $u_i\ge1$, fixed $A_i\in S$ with torsion-free eigenvalue groups and finitely many $B\in S$.
\end{lemma}
\begin{proof}
By Jordan form, a regular function on $A^j$ has the form $\sum_\lambda p_\lambda(j)\lambda^j$ with distinct nonzero bases. If $E$ shifts $j$ by one, $E-\lambda$ lowers degree on the $\lambda$-term and is invertible on all other terms of bounded degree. Applying enough shifts to kill all but one term shows that a sum vanishing for $j\ge1$ vanishes for every integer $j$. Taking $j=-1$ gives $A^{-1}$ in the closure. Hence $G=\cl_{\GL_n}S$ is a group.

For a transcendence basis $t$ of $K_0/\Q$, all roots of unity in the splitting field of the characteristic polynomial of any $A\in S$ have degree at most $n![K_0:\Q(t)]$ over $\Q$. Take a common multiple $e$ of their possible orders. The eigenvalues of $A^e$ generate a free abelian group. Order its elements lexicographically in a basis. Two nonzero sums as above have nonzero product, since the largest base in the product occurs just once and its coefficient is a product of nonzero polynomials. Thus the closure of the positive powers of $A^e$ is irreducible.

Starting with $\{I\}$, append such closures and close the product whenever it grows. Each contains $I$, so every step raises dimension. After at most $n^2$ steps the result lies in $G^\circ$ and contains every $e$th power in $G$ by density. It equals $G^\circ$ since the power map has differential $eI$ at $I$. Translate by one point of $S$ in each component.
\end{proof}

\begin{theorem}[Invertible action]\label{th:unit}
At fixed width one can compute $\widetilde G_t,\mh_t$, generators up to closure and scalars, and decide whether all ordinary transfers lie in $\mh_t$. The invertible directions are torsion exactly when $G_t^{\rm ord}$ is finite, equivalently $\dim\widetilde G_t=1$. One can list this group with witnesses or find a direction of infinite order.
\end{theorem}
\begin{proof}
Enumerate invertibles with $2I$ for scalars. Compute their group closure \cite{DJK}, eliminate the inverse determinant and test $(\det)P$ for each resulting homogeneous equation $P$ by Theorem~\ref{th:identity}. Success certifies the group. Lemma~\ref{lem:wordfamilies} ensures termination. Drop $\det$ to test all transfers.

Under projective torsion the $A_i$ are diagonalizable with torsion ratios in a torsion-free group, hence scalar. Only the directions of $B$ remain. Conversely dimension one leaves a zero-dimensional, hence finite, quotient by scalars. Multiply generators to exhaustion in this case. Otherwise enumerate until the common exponent of Proposition~\ref{prop:spectralcut} fails to give a scalar \cite[cf.\ Lemma~2.7]{Xia4}.
\end{proof}

\begin{theorem}[Simultaneous substitution and word length]\label{th:wordspan}
Any fixed finite algebraic list in $\mh_t$ is query-available by inverse bending. For $r>0$ marks of one target the query count and word length in fixed ordinary invertibles are at most $h_n(r)=\binom{n^2+r-1}{r}$. The same holds for the closed scalar cone of words in any fixed finite list of $n\times n$ matrices, including singular ones, with queries to that list.

For either list the word length is also $O(r^{n-1})$, with a constant depending on the list. For $n\ge2$ this exponent is sharp for linear reconstruction of tensor powers, even for a single target.
\end{theorem}
\begin{proof}
At the $r$ marked sites insert the same matrix $W$. The value is a homogeneous polynomial of degree $r$ in its entries. Thus it suffices to write
\[
        v_r(T)=\sum_i c_i v_r(W_i),
\]
where $v_r$ lists the $h_n(r)$ degree-$r$ monomials and $T$ is the desired matrix. The same linear combination of oracle answers gives the value at $T$.

For $\mh_t$ use the generators of Theorem~\ref{th:unit}. Read words in order of length, starting with $I$ or, for nonempty words, with the letters. Retain a word only when its vector increases the span. Left multiplication acts linearly on these vectors, so extending only retained words spans every length in turn. The final span contains $v_r(T)$ by homogeneity and closure. If the final span has dimension $h$, we retain $h\le h_n(r)$ words, each of length at most $h$. The entries and the minors used in elimination have polynomial bit length over a fixed number field. Repeat for each of the fixed targets.

For the sharper length bound, $v_r(W)$ and $W^{\otimes r}$ have the same entries up to repetition. Hence bounds on lengths add under products of a bounded number of factors. The powers of an $a\times a$ matrix span at most $a$ dimensions by Cayley--Hamilton. Their $r$th tensor powers therefore span at most $\binom{a+r-1}{r}$ dimensions. The first dependence persists under multiplication. In Lemma~\ref{lem:wordfamilies} truncate each exponent at this bound. This gives length $O(r^{n-1})$ for invertible letters.

\emph{Singular letters.} We use the rank stratification of matrix products \cite{HOPW,AMNSW}. For each rank $s$ choose a finite list of rank-$s$ words whose $v_s$ form a basis among all such words. If $\rank(XWY)=s$ for some rank-$s$ word $W$, a word on the list works as well. Indeed each $s$-minor of $XWY$ is linear in $v_s(W)$.

Induct downwards on the rank $s$ of a product, the zero product being trivial. Cut from the left whenever the current piece first reaches rank $s$, then restart. Each piece $B_i$ is a higher-rank prefix followed by one letter. These pieces and the final higher-rank tail satisfy the bound by induction. Every nonempty interval of pieces has rank $s$.

At each interior position $i$ choose $A$ from the list with $\rank(B_{i-1}AB_{i+1})=s$. The choice exists since $B_i$ works. Scan these positions from the left, jumping from each choice to its last occurrence and resuming just beyond it. There are at most as many steps as choices. We need only bound the product $P$ strictly between two occurrences of the same $A$ when it contains at least three pieces.

Let $P=BRD$ with first and last pieces $B,D$. Factor $A=UV^\T$ with $U,V$ of full column rank and put $L(W)=V^\T WU$. The two choices give $\rank(AB)=\rank(DA)=s$. Since $\im P=\im B$ and $\ker P=\ker D$, $L(P)$ is invertible. Since $R$ is a nonempty interval of rank $s$, the same list supplies $Z$ with $P_0=BZD$ of rank $s$. It has the same image and kernel, so $L(P_0)$ is also invertible. Now
\[
       P=P_0 U\bigl(L(P_0)^{-1}L(P)L(P_0)^{-1}\bigr)V^\T P_0 .
\]
Indeed both sides have image in $\im B$, kill $\ker D$, and agree after applying $L$, which determines such a map.

The invertible values of $L$ are closed under multiplication since $L(W)L(W')=L(WAW')$. Adjoin $I_s$ and apply Lemma~\ref{lem:wordfamilies}. The middle matrix in parentheses belongs to the resulting group closure. Its lift between $U$ and $V^\T$ needs length $O(r^{s-1})$ by the powers argument, since each product of $L(W_i)$ lifts to $AW_1A\cdots W_jA$ and the identity lifts to $A$. Both copies of $P_0$ already satisfy the bound. This completes the induction. For nonempty words reserve the last letter. The search by length already stops at this bound and needs no auxiliary list.

\emph{Sharpness.} Use just $C=\diag(p_1,\ldots,p_n)$ with distinct primes and $p_1$ largest. Rescaled powers converge to $T=e_1e_1^\T$. If $T^{\otimes r}=\sum_j c_j(C^j)^{\otimes r}$, the polynomial $\sum_j c_j X^j$ equals one at $p_1^r$ and zero at all other products of $r$ primes from the list. Unique factorization gives $\binom{n+r-1}r-1$ distinct zeros, bounding the required degree from below. They also force at least $\binom{n+r-1}r$ terms. Take real parts of the coefficients, divide out the lowest power and apply Rolle's theorem inductively.
\end{proof}

\begin{cor}[Stability]\label{cor:coneaction}
Finite cone lists may act independently on fixed bundles through any fixed contraction sequence. They preserve all scalar-saturated Zariski table closures and groups $\ggg_s$.
\end{cor}
\begin{proof}
The new diagrams depend polynomially on the added maps. Density puts their values in the old closures. Intersect with the invertible open set for the groups.
\end{proof}

Extraction can enlarge the ordinary group \cite{Zhou}.

\phantomsection\label{sec:inter}\label{sec:interpolation}

Let $h=\dim\Span\{v_r(W):W\text{ a word}\}$. A common list spanning the powers of all targets needs exactly $h$ queries, since the words themselves are targets. A degree-$r$ form annihilates the sampled span exactly when it vanishes on the word cone. Thus $h$ is the Hilbert function of its projectivization, eventually a polynomial of degree $\dim\ggg_t$ for $\mh_t$ \cite[Chapter~9]{CLO}. For restricted contexts one can quotient by all tensors on which the permitted contractions vanish. For a chain there is an exact formula.

Use the starter $s$, recursion $M$ and finisher of \cite[Section 1.3.3, Lemmas 5.13, 5.18, 5.34--5.37, 8.5--8.7]{CCbook}. Start beyond any zero-primary part with $s\ne0$. On $W=\Span\{M^js:j\ge0\}$ each distinct eigenvalue $\lambda_i$ has one Jordan block of length $\ell_i$ by cyclicity. Put
\[
       \theta_\nu=\prod_i\lambda_i^{\nu_i},\qquad
       b_\nu=\sum_i\nu_i(\ell_i-1),\qquad
       \Theta_n=\{\theta_\nu:|\nu|=n\}.
\]

\begin{theorem}[Chain rank]\label{th:chainrank}
The first $R_n$ samples $(M^js)^{\otimes n}$, $j\ge0$, form a basis of all such samples, where
\begin{equation}\label{eq:chainrank}
        R_n=\sum_{\theta\in\Theta_n}
               \left(1+\max_{\substack{|\nu|=n\\\theta_\nu=\theta}}
                                     b_\nu\right).
\end{equation}
They interpolate every degree on $W$ iff the ratios $\lambda_i/\lambda_1$ for $i>1$ are multiplicatively independent and $\sum_i(\ell_i-1)\le1$. For fixed gadgets attainable evaluations have polynomial-time reconstruction.
\end{theorem}
\begin{proof}
Change binomial Jordan coordinates to $\lambda_i^j j^k$ for $0\le k<\ell_i$. Monomials give precisely $\theta_\nu^j j^b$, $0\le b\le b_\nu$. Distinct pairs give independent sequences by Lemma~\ref{lem:wordfamilies}. First dependence persists by shifting. Elimination uses at most $\binom{n+\dim W-1}n$ coordinates of polynomial bit size.

A ratio relation gives distinct multiplicities of equal total degree and frequency by separating signs, and conversely. Within a multiplicity vector a block of length three repeats $0+2=1+1$, two blocks of length two repeat $0+1=1+0$. With one extra coordinate $b$ counts its uses uniquely.
\end{proof}

For $s=(1,1,1)^\T$, the diagonals $(1,2,3)$ and $(1,2,4)$ give ranks $\binom{n+2}2$ and $2n+1$. Both interpolate fully on the first two coordinates.

\begin{theorem}[Stable powers and rank loss]\label{th:projector}
Let $T$ be a query-available transfer of dimension $n$ with stable image $W$ and stable kernel $N$. Any finite list of $(T|_W)^j\oplus0_N$, $j\in\Z$, is jointly available. An invertible $T$ of infinite projective order yields a transfer of rank between one and $\lfloor n/2\rfloor$ on the same chain.
\end{theorem}
\begin{proof}
For $W\ne0$ start with $T^n$. On $W$ the shift is invertible, so Theorem~\ref{th:chainrank} for left multiplication recovers every fixed exponent, including zero and $-1$. With $s$ nonzero eigenvalues and maximum corresponding block length $a$, $r$ marks cost at most $\binom{r+s-1}{s-1}(r(a-1)+1)$ samples.

Suppose a ratio has infinite order. Modulo torsion the eigenvalue group is free abelian, so an integer homomorphism separates the two eigenvalues. Give each eigenvalue its resulting weight and let $w$ be the minimum. A sample with $r$ marks has the form $\sum_\theta\theta^j p_\theta(j)$. Extract
\[
                   \sum_{\operatorname{wt}(\theta)=rw}p_\theta(0).
\]
Every contributing product uses only minimum-weight eigenvalues, and evaluation at zero removes their nilpotent terms. This inserts their joint primary projector at every mark, even when several products have the same frequency. Negate the weight to obtain a disjoint image and keep the smaller one. Such a projector can be found by testing primary sums in the power cone (Theorem~\ref{th:unit}).

Otherwise a power scales to $I+N_0$ with $N_0^a=0\ne N_0^{a-1}$ and $a>1$. In $(I+N_0)^j$ the leading coefficient is $N_0^{a-1}/(a-1)!$. Extracting degree $r(a-1)$ forces this coefficient at all $r$ marks. Its image lies in its kernel, so its rank is at most $n/2$.
\end{proof}

This recovers the stable projection and inverse \cite[Lemmas~7.23 and~7.48]{CCbook} and Zhou's $(r+1)^2$ bound for $s,a\le2$ \cite{Zhou}.

\subsection{Closed diagrams and their span}\label{sec:tower}

\begin{definition}[All arities]\label{def:all}
Put $V_t=V^{\otimes t}$, $V_0=K$. Bend $m$ ports by $B_m$ to form rescaled ordinary maps $\Rsp(m,n)\subseteq\Hom_K(V_m,V_n)$ including zero. Set $\Lsp(m,n)=\Span_K\Rsp(m,n)$ and
\begin{align}
 \Nsp(m,n)&=\{T\in\Lsp(m,n):\tr_{V_m}(YT)=0
                 \text{ for all }Y\in\Lsp(n,m)\},\label{eq:negl}\\
 \Qsp(m,n)&=\Lsp(m,n)/\Nsp(m,n).\label{eq:qsp}
\end{align}
Maps outside $\Nsp$ are visible. Write $S_t^{\rm lin}=\Rsp(t,t)$, $A_t=\Lsp(t,t)$.
\end{definition}

\begin{theorem}[Closed tests]\label{th:all}
Two maps have the same image in $\Qsp$ exactly when substitution preserves every closed value. The spaces $\Qsp$ and their composition, products and contractions are determined by the closed values on indexed graphs.
\end{theorem}
\begin{proof}
Removing one occurrence in a closed graph leaves an opposite test. Thus the maps in $\Nsp$ remain invisible under every further wiring, and we can replace occurrences one by one. Pair formal diagrams by the values of their closures. The quotient by the kernel of this pairing is precisely $\Qsp$ in each arity \cite{Regts,Schrijver}.
\end{proof}

\phantomsection\label{sec:invariants}\label{sec:trace}

\begin{theorem}[Closed values]\label{th:orbit}
For indexed alphabets of the same types on $K^d$, $z\equiv_Z w$ iff their orthogonal orbit closures meet, equivalently contain the same unique closed orbit. For real inputs real orthogonal equivalence suffices in both directions \cite{Young25}. For full diagram traces see Schrijver \cite[Theorem~2 and the undirected variant]{SchrijverTrace}. For the complex bipartite form see \cite[Theorem~19]{CY26}.
\end{theorem}
\begin{proof}
Lemma~\ref{lem:covariant} at zero ports spans the invariants. These separate closed orbits of reductive groups \cite{DK,MFK}.
\end{proof}

Compute a closed representative $z^\circ$ by minimizing orbit dimension on the closure from Theorem~\ref{th:span}. Bound the rank of $D\mapsto D\cdot x$ on $\mathfrak{so}_d$ by successive minors. Boundaries have smaller orbits \cite{Humphreys}.

\begin{theorem}[The span on a closed orbit]\label{th:fixer}
Let $z^\circ$ be such a representative and $\hh=\Stab_{\OO(V)}(z^\circ)$. Then
\[
        \Lsp_k(z^\circ)=(V^{\otimes k})^{\hh},\qquad
        \Lsp(m,n;z^\circ)=
                \Hom_{\hh}(V^{\otimes m},V^{\otimes n}).
\]
The group $\hh$ is reductive and the trace radical is zero on these spaces. For the original alphabet $\Qsp$ is isomorphic to the resulting system of intertwiners.
\end{theorem}
\begin{proof}
The orbit is affine $\OO(V)/\hh$, so $\hh$ is reductive \cite{DK,MFK}. A fixed $u$ gives a regular map $gz^\circ\mapsto gu$ there \cite{Regts,DR}. Apply Theorem~\ref{th:span} and bend. On simple multiplicities the pairing is ordinary trace times simple dimension, hence nondegenerate. Use Theorems~\ref{th:orbit} and~\ref{th:all}.
\end{proof}

For directed types use $\prod_e\GL(V_e)$ acting dually at opposite ends. The first fundamental theorem \cite{Weyl} pairs only vectors and covectors of the same type, so Lemma~\ref{lem:covariant} and the orbit and span arguments carry over.

\begin{lemma}[Trace algebra]\label{lem:trace}
For unital $A\subseteq\End V$ with $A/\Jac(A)=\prod_i\Mat_{n_i}(K)$ and composition multiplicities $m_i(M)$ on a finite module,
\[
        \tr_M(a)=\sum_i m_i(M)\tr(a_i),\qquad
        \{a:\tr_V(ab)=0\ \forall b\in A\}=\Jac(A).
\]
\end{lemma}
\begin{proof}
Use a composition basis \cite{Webb}. Every simple occurs in $V$ since lifting a missing block identity would give a nilpotent with nonzero idempotent image. Test matrix units in characteristic zero.
\end{proof}

\subsection{Extracting a factor}\label{sec:factor}\label{sec:balance}

\begin{theorem}[Tensor-square replacement]\label{th:square}
Replacing $f_j$ by $f_j^{\otimes m_j}$ for fixed $m_j>0$ preserves Turing degree.
\end{theorem}
\begin{proof}
Split packets in one direction. Nonzero graphs give count residues closed under addition by disjoint union, hence a subgroup of $\prod_j\Z/m_j$. Outside it return zero. Otherwise append a fixed witness for the inverse residue, group packets and divide by its value \cite{MWXZ,Xia4}.
\end{proof}

For a label $f=\bigotimes_{i=1}^m g_i\ne0$, mark individual $g_i$ with counts $n_i$. Nonzero closed graphs give an additive monoid $\mathcal H$ of imbalances $(n_i-n_m)_{i<m}$ with units $\mathcal U=\mathcal H\cap(-\mathcal H)$.

\begin{theorem}[Decomposition lemma]\label{th:pad}
At unit imbalance marked evaluation is equivalent to original evaluation with linear growth. After splitting original products, any component outside $\mathcal U$ forces zero. If $\mathcal H=\mathcal U$, all factors may be adjoined jointly, in particular for real factors with equality edges.

For $f=u\otimes v$ one can always adjoin at least one factor, and both if every nonzero marked graph is balanced.
\end{theorem}
\begin{proof}
For an imbalance $h\in\mathcal U$, append a nonzero marked graph of imbalance $-h$. All factor counts are now equal, so we can group the marks into copies of $f$ and divide the answer by the appended value. Only fixed witnesses for both signs of a lattice basis of $\mathcal U$ are needed, since the basis coefficients grow at most linearly in $\|h\|$. In a nonzero graph of total imbalance zero the other components witness the inverse imbalance of any one component. This proves the component test after padding.

For real products take real factors by slicing at a nonzero entry. Joining $g_i$ to itself gives $\|g_i\|^2>0$. These graphs realize $2e_i$ and $-2\sum_{i<m}e_i$, hence every even vector. For $h\in\mathcal H$ this gives $-h=h-2h\in\mathcal H$.

For two factors, suppose first that every nonzero marked graph is balanced. Unequal counts give zero, and equal counts can be paired arbitrarily. Otherwise take a nonzero witness with $a>0$ more copies of $u$ than of $v$, interchanging names if necessary. Pair as many marks as possible. At each remaining $u$ use $u\otimes v$ and leave the $v$ ports free. The output is the witness value times $v^{\otimes a}$. Theorem~\ref{th:square} gives $v$.
\end{proof}

Thus rank one on $t$ wires supplies a $t$-ary factor. For odd $t$ this changes parity at fixed dimension.

\phantomsection\label{sec:saturation}

For closed $z$ let $H=\Stab_{\OO(V,B)}z$ with character group $X^*(H)$. Write $C,C^{\rm f}$ for ordinary and iterated factor directions.

\begin{theorem}[Factor extraction]\label{th:saturation}
(i) Every nonzero $g\in C^{\rm f}$ transforms by a character $\chi_g$ of $H$. Nonzero contractions and products multiply characters. The trivial part is exactly $C$.

(ii) For any finite list $g_i$ a nonzero closed marked diagram with counts $n_i$ exists iff $\prod_i\chi_{g_i}^{n_i}=1$. Adjoining the list preserves complexity with at most one query and linear growth.

(iii) Complements $a_i$ may be chosen so $(z,g_1,a_1,\ldots,g_s,a_s)$ stays closed. Every alphabet admits a value-equivalent closed starting representative.
\end{theorem}
\begin{proof}
Keep every discarded factor on free ports. This realizes $g\otimes a$ by an ordinary diagram. Since $H$ fixes this product, it acts on the two lines by inverse characters, regular by reading one nonzero coordinate. Contraction and tensor product multiply characters. If $g$ is fixed, so is $a$, and Theorem~\ref{th:fixer} supplies an ordinary cap nonzero on $a$. This proves (i).

A nonzero closed value forces the total character to be trivial. Conversely, a fixed marked product has a nonzero cap by the same theorem. For the reduction choose $m=\max_i n_i$ copies of $\bigotimes_i(g_i\otimes a_i)$. After reserving the prescribed marks, the complementary product is fixed too. A cap for it witnesses the inverse imbalance. Theorem~\ref{th:pad} therefore needs only its fixed lattice witnesses, even when $m$ grows with the input.

In the enlarged orbit closure move the original tuple back to $z$. Product equations leave only rescalings $(t_i g_i,t_i^{-1}a_i)$, preserving stabilizers and orbit dimension. This excludes boundary orbits. Start with Theorem~\ref{th:orbit} for arbitrary inputs.
\end{proof}

\begin{cor}[Bounded boundary]\label{cor:factorwitness}
For closed $z$, a nonzero $k$-port direction belongs to $C^{\rm f}$ iff it is the image of an ordinary rank-one transfer on $k$ wires. One may require idempotence up to scale.
\end{cor}
\begin{proof}
Cap $g\otimes a$ by $Y$ with nonzero value. Then $gY(-\otimes a)$ has nonzero trace. Conversely bend and factor.
\end{proof}

\begin{theorem}[Finite extension]\label{th:extension}
For closed $z$ put $n=d^t$ and use hats after extraction. Then $\ggg_t\triangleleft\widehat{\mathbf G}_t$ with finite quotient $D_t$ of occurring characters and the same identity component. For finite original groups
\[
 1\longrightarrow G_t^{\rm ord}
   \longrightarrow\widehat G_t^{\rm ord}
   \xrightarrow{\ \chi\ } D_t\longrightarrow 1,\qquad
                          D_t\le X^*(H)[n].
\]
Minimum positive transfer rank is unchanged at each width. Thus \tagcase{F0} keeps only invertible nonzero binaries, unlike \tagcase{F1}.
\end{theorem}
\begin{proof}
Conjugation by $h^{\otimes t}$ scales an extracted invertible $T$ by $\chi_T(h)$. Determinants give $\chi_T^n=1$, so the characters factor through the finite component group. Their monoid is a group. The character classes are disjoint and closed in $\PGL_n$, hence open in their union. Theorem~\ref{th:saturation}(i) identifies the kernel on closure. A finite monoid of invertibles is a group.

For an extracted square transfer $F$, partially trace the rank-one map on its vectorization from Corollary~\ref{cor:factorwitness} over the input bundle. This gives ordinary $FL$ with nonzero trace and rank at most $\rank F$. Inclusion gives the reverse bound.
\end{proof}

\begin{cor}[Counting products of pairs]\label{cor:not}
On a closed orbit of type \tagcase{F0} with $d>1$, let $G$ be the binary group and $A$ its span. The number of nonzero ordinary directions paired on $2k$ ordered ports is
\[
       (2k-1)!!\,|G|^k\,|D_1|^{k-1},\qquad
              |D_1|\dim A\le d^2 \qquad(k\ge1).
\]
Singleton factors and column \tagcase{T} are excluded. In any row, if $|H/H^\circ|$ is coprime to $d$, in particular for connected $H$, every extracted invertible direction is ordinary at every width.
\end{cor}
\begin{proof}
A singleton gives an ordinary rank-one binary by Corollary~\ref{cor:factorwitness}. All extracted binaries are invertible by Theorem~\ref{th:extension}, so the matching is unique. On each matching choose $k-1$ characters freely. The product-one rule of Theorem~\ref{th:saturation} fixes the last, and each character gives $|G|$ choices. Distinct choices give distinct factor lines.

Each coset spans $TA$ for a representative $T$. Distinct character spaces add directly in $\Mat_d(K)$. Coprimality forces $D_t$ trivial since character orders divide $d^t$.
\end{proof}

For $T=\diag(1,-1)$ the alphabet $\{T\otimes T\}$ is closed by reality \cite{DK}. Nonzero cycles use evenly many $T$'s, leaving even count on the open path. Extraction enlarges $[I]$ to $C_2$. Swapping states negates $T$, so each four-port matching gives exactly $I\otimes I$ and $T\otimes T$.

\subsection{Size and width of witnesses}\label{sec:proofwidth}

We bound vertices to control bit lengths and open ends to control table sizes.

\begin{theorem}[A bound independent of the number of labels]\label{th:boundedspan}
On $n$ states let $k\ge1$ bound all input arities and the boundary size $h$. Put $m=n(n-1)/2$ and $a=2\binom{nk+m}{m}$. The boundary span is generated by diagrams with at most
\begin{equation}\label{eq:recognitionbound}
       B_{n,h}(k)=2+\bigl(a+\min\{n^h,a+n\}\bigr)4^{n^2-m}k^{2m}
\end{equation}
vertices. Write $B_n(k)=B_{n,4}(k)$. For fixed $n$ the bound is polynomial even at $h=k$.
\end{theorem}
\begin{proof}
For $h=0$ use the empty diagram. Otherwise let $u$ detect an output by pairing. Every orbit span here has dimension at most $a$. Indeed the Cayley charts $E(I-A)(I+A)^{-1}$, $A^\T=-A$, for $E$ identity or a reflection are dense in the two components of $\OO_n$. Clearing $\det(I+A)^k$ leaves degree at most $nk$ in $m$ variables.

Use the orbit span of $z$ and for $u$ the smaller of its full space and its orbit span plus the standard representation at zero. The kernel is finite (fixing all pure powers preserves every line). With quadratic group equations and action degree $k$, Derksen \cite[Theorem~1.1 and Proposition~1.2]{DerksenBound} bounds null-cone degree by $2^{n^2-m}k^m$ and generator degree by \eqref{eq:recognitionbound}. Our invariant is linear in $u$, so some bihomogeneous generator linear in $u$ survives. Extend by equivariant projections, drop the zero vector and polarize. Lemma~\ref{lem:covariant} gives a detected wiring of the required size.
\end{proof}

\begin{lemma}[Width]\label{lem:widthspan}
For fixed $n\ge2$, wirings on $n$ states with prescribed input list and output of arities at most $k\ge1$ are spanned as multilinear maps by wirings on that list of width at most $c_n k$ for computable $c_n$. Width counts open legs at every product, permutation and contraction.
\end{lemma}
\begin{proof}
View wirings as $\OO(n)$-invariants including the dual output. Sum $H_a=\mathrm i(E_{uv}-E_{vu})$ over wires for $u<v$, with $s=\binom n2$ generators. The Casimir operator $C=\sum_a H_a^2$ is initially bounded by $R^2 I$ for $R=\alpha_n k$, $\alpha_n\ge\sqrt s$. On an irreducible first appearing at $j$ wires, pair contractions vanish. Since $\sum_a H_a\otimes H_a$ on two wires is swap minus equality contraction and reinsertion,
\[
 C=j(n-1)I+2\sum_{u<v}\operatorname{Swap}_{uv}
   =\sum_{a,b=1}^n E_{ab}^{\rm tot}(E_{ab}^{\rm tot})^*-jI
   \ \ge\ (j^2/n-j)I ,
\]
by keeping diagonal terms of the total matrix units, which sum to $jI$. Thus each irreducible below the bound fits on $2nR$ wires.

Divide generators by $R$ and put $C_S=\sum_a A_{a,S}^2$ for their squared total action on inputs $S$. With $r>M=M(n)$ inputs it suffices to fuse sets $2\le|S|\le M$ in the part $C_S\le1$. Otherwise a unit invariant $v$ orthogonal to all such fusions lies in every $C_S>1$, since spectral projections preserve invariants. For a random $M$-set $T$,
\[
        \mathbb E C_T=(M/r-q)\sum_i C_{\{i\}}+qC_{[r]},\qquad q=\frac{M(M-1)}{r(r-1)} .
\]
Total action cancels the output on $v$, so some $T$ has expectation at most $M$.

Set $K=2ns$. Among $M$ vectors of norm at most $K$ in $\R^s$ with sum of norm at most $2\sqrt M$, some subset of size at least two sums to norm below $1/2$. Indeed order after centering by Steinitz \cite[Theorem~2.1]{SteinitzVectors}. The first $\lfloor\sqrt M\rfloor$ original partial sums lie within radius $2sK+2$. For computably large $M$ two even prefixes occupy the same grid cell of diameter below $1/2$.

Read vectors by the tensor product $V$ of wire isometries $w\mapsto(\sqrt{(I\pm H_a)/(2s)}\,w)_{\pm a}$ on $T$. Assign outcome $\pm a$ the vector $\pm s e_a/R$, summing within each input to norm at most $K$. For $S\subseteq T$ let $X_{a,S}$ be the diagonal sum coordinate and $Y_S=\sum_a X_{a,S}^2$. Then
\[
 \|X_{a,S}V-VA_{a,S}\|\le(s/R)\sqrt{2nMR},
 \qquad \|Y_SV-VC_S\|\le\delta=2s^2MK\sqrt{2nM/R}.
\]
Indeed each coordinate compresses to the normalized generator, so errors on different wires are orthogonal, each at most $s/R$. For squares use $\|X\|,\|A\|\le MK$.

Under the squared components of $Vv$, $\mathbb E Y_T\le M+\delta$. Thus with probability above $1/2$ some eligible $S$ has $Y_S<1/4$. For $P=\one[Y_S<1/4]$ and $Q=\one[C_S>1]$,
\[
 \|PVQ\|\le\|PVQC_S\|\le\|Y_S PVQ\|+\delta
                         \le\tfrac14\|PVQ\|+\delta .
\]
Since $Qv=v$, the union has probability at most $2^M(4\delta/3)^2$, a contradiction for computably large $\alpha_n$.

Keep the irreducibles with unscaled Casimir at most $R^2$ in each fusion. Embed and retract one irreducible copy at a time on at most $2nR$ wires, summing over multiplicities. The same bound now applies at the next step. Iterate until at most $M$ inputs remain. Each fusion expands into pairings by \cite{Weyl}, using each input once and width at most $(M+1)2nR$.
\end{proof}

\begin{theorem}[Smallest witnesses for homogeneous tests]\label{th:smallestwitness}
Fix $d\ge2$, boundary size $h$ and finitely many homogeneous rational equations there. Let $k$ be the maximum of $h$, two and the input arities, and let $s\ge1$ bound test degrees. Any failure has a witness with $k^{O_{d,h,s}(1)}$ vertices.

For dense tables of bit length $N\ge2$ over a common number field of variable degree in a power basis, decision and minimum-vertex search take deterministic polynomial time. With individual minimal polynomials and isolating rectangles the cost is $N^{k^{O_{d,h,s}(1)}}$, polynomial at bounded arity.
\end{theorem}
\begin{proof}
For a nonzero constant equation use bare wires at even boundary or one odd label with loops and wires at odd boundary, if one exists. For degree $r>0$, \eqref{eq:replica} linearizes the test on $n=d^r$ states. Apply Theorem~\ref{th:boundedspan}.

For each equation queue the empty diagram, wire and synchronized labels by vertex count. Retain an entry if independent at its boundary. Queue adjacent swaps, contractions and products in both orders with all retained entries including itself, respecting size and width $W=\lceil c_n k\rceil$. Drop circles. By multilinearity and additive cost every bounded construction is spanned at no greater cost. Lemma~\ref{lem:widthspan} preserves vertices, so take the cheapest violating output.

At most $\sum_{h\le W}n^h$ entries survive, polynomial since $d^k=O_d(N)$. Their coordinates sum at most $n^{O(kB_{n,h}(k)+W)}$ polynomial-length products. Clearing input and multiplication denominators gives polynomial bits for exact elimination on original vectors.

For separate fields enumerate bounded diagrams and expand tests $x=\sum_j x_j$ in time $N^{k^{O_{d,h,s}(1)}}$. Each term lies in a field $K_j$ generated by $k^{O_{d,h,s}(1)}$ entries. Test
\[
  x=0\quad\Longleftrightarrow\quad
  \sum_j\frac{\Tr_{K_iK_j/K_i}(x_j)}{[K_iK_j:K_i]}=0
             \quad\text{for every }i .
\]
Under a Galois-averaged inner product the sums are projections of $x$ onto the $K_i$, whose sum contains $x$.

For $a$ entries of a pair take their tensor algebra of dimension $D\le N^a$. A linear combination with coefficients $1,t,\ldots,t^{a-1}$ separates its points outside $(a-1)\binom D2$ integers. Test the multiplication characteristic polynomial for squarefreeness, change to that power basis, factor \cite{LLLfactor} and select by refining rectangles \cite{BPR}. Discriminant and root bounds give separation $2^{-\operatorname{poly}(D,N)}$ or greater. Determinant bounds give polynomial bit cost in $D,N$ including relative traces. Use one basis per $K_i$. Since $a\le k^{O_{d,h,s}(1)}$ and $k=O(\log N)$ this proves the second time bound.
\end{proof}

\section{Trace induction and rank reduction}\label{sec:reduction}
Cutting a cycle edge leaves a connected diagram with matrix $X$. Closing against $Y$ gives $\tr(XY)$. These pairings recover the minimum number of states and the contributions of individual summands.

\subsection{Connected components}\label{sec:higher}\label{sec:traceinduction}

Use equality coordinates and discard scalars. If unaries occur, pair odd labels by Lemma~\ref{lem:odd}. With arities at least two, every connected closed graph is a cycle or has a vertex of degree at least three. Call the latter graphs \emph{branching} and write $Z_z^+$ for their values. Isometries preserve the form and labels.

Connected binary diagrams span a unital algebra $A$, branching ones a two-sided adjoint-stable ideal $J$. Set
\begin{equation}\label{eq:branchtrace}
 R_J=\{X\in J:\tr(XY)=0\ \forall Y\in J\},\quad
 \widehat J=J/R_J,\quad \tau([X])=\tr X .
\end{equation}
Let $e$ be the quotient unit, zero for the zero algebra. A model is active if branching port images propagated by binary paths span its state space. Allow the empty model for zero branching values. Sums below are simultaneous orthogonal sums.

\begin{theorem}[Trace induction]\label{th:traceinduction}
Let $z$ be a finite algebraic alphabet of arities at least two.

(i) The least dimension realizing $Z_z^+$ on the same indexed types is $d_+(z)=\tau(e)\le\dim V$. An active closed realization there is unique up to isometry.

(ii) It decomposes uniquely and computably into distinct active closed indecomposables $z_i$ with positive multiplicities $m_i$,
\begin{equation}\label{eq:branchsplit}
 Z_z^+ = \sum_i m_i Z_{z_i}^+,\qquad
 d_+(z)=\sum_i m_i \dim V_i,\qquad
 \Hol(z)\eT\bigoplus_i\Hol(z_i).
\end{equation}
On the right the input selects one model. The empty list gives $\FP$. Every summand is smaller unless one copy uses all states.

(iii) For distinct such $z_i$, the functions $Z_{z_i}^+$ are linearly independent over $\C$. Evaluating a fixed algebraic combination is equivalent to evaluating the types with nonzero coefficients, with boundedly many queries per component.
\end{theorem}

\phantomsection\label{sec:radtrace}

\begin{lemma}[Branching ideal]\label{lem:branchideal}
$R_J=J\cap\Jac(A)$. The semisimple quotient ideal $\widehat J$, trace and actions of binary words are determined by $Z_z^+$.
\end{lemma}
\begin{proof}
Modulo the radical, $J$ occupies full blocks with positive trace multiplicities by Lemma~\ref{lem:trace}. Thus the kernel is as claimed. Equivalently pair formal connected branching transfers by closing their concatenation and divide by the kernel. Concatenation, closure and attaching words use only branching values.
\end{proof}

Thus $\tau(e)$ counts dimensions with multiplicity, a lower bound independent of cycle values. Zero the branching labels to form $z^0$. Compute a connected binary basis on $z\oplus z^0$ by Theorem~\ref{th:span}. Drop closed components and subtract diagonal blocks to cancel paths. On the resulting spanning list $X_i$ let $G_{ij}=\tr(X_i X_j)$ and $t_i=\tr X_i$. A lift of $e$ solves
\begin{equation}\label{eq:tracealgorithm}
                 Gc=t,\qquad d_+=t^\T c .
\end{equation}
Any solution works since $t$ annihilates $\ker G$. For ternary equality the connected span is scalar, giving $G=(d),t=(d)$ on $I$, although two separate loop unaries give the all-ones matrix.

Hence $\sum c_i Z_i^+=0$ iff $\sum c_i\tr X_{ii}=0$ on the sum's branching ideal, by cutting a cycle edge. Unaries need pairing. With $(1,i)^{\otimes3}$ and $(1,0)$ a three-leaf star gives one while cycles vanish.

\begin{theorem}[Reachable space]\label{th:branchcore}
Let $\mathcal B_0$ be generated unitally by binaries and adjoints and $W_0$ the sum of branching port images. With arities at least two, projection to $W/R$ for $W=\mathcal B_0W_0$, $R=W\cap W^{\perp_B}$ preserves branching values and Turing degree with the induced form and binary operators.
\end{theorem}
\begin{proof}
Binary paths preserve $W,W^\perp,R$. Suppress them between branching ports, including loops. Each $B(x,Ty)$ descends to the quotient with reversal acting by adjoint. Encode $T$ by the inverse quotient form. Keep labels in both directions and evaluate cycles separately. Closing $W_0$ under generators takes at most $d$ strict increases. Repeat after dimension drops.
\end{proof}

\begin{lemma}[Closed sums]\label{lem:sumclosed}
For common arities at least two orthogonal sums are closed iff each summand is. Reached spaces add.
\end{lemma}
\begin{proof}
In adapted coordinates diagonal and off-diagonal Lie actions produce pure and mixed slots, hence orthogonal images. Thus sums of norm minima are critical \cite{KN}. Conversely degenerating one nonclosed summand lowers the diagonal action rank. Off-diagonal rank is constant along block changes and cannot rise by minors. The full orbit dimension therefore drops. Supported covectors isolate each summand's columns and paths preserve them.
\end{proof}

\begin{lemma}[Realizing the ideal]\label{lem:active}
On a closed orbit $A$ is semisimple. The unit $E$ of $J$ is self-adjoint with image $W$, giving an active closed model of dimension $\tau(e)$.
\end{lemma}
\begin{proof}
Put $U=\Lsp_1(z)$. By Theorem~\ref{th:fixer} its form is nondegenerate and $\End_\hh(V)=A+U\otimes U$ since separated ends contribute products. Thus $A$ preserves $U,U^\perp$ and on $U^\perp$ acts as the full semisimple commutant.

For $0\ne u\in U$ take a connected unary diagram pairing nontrivially with $u$. Cut a cycle edge, present by the degree sum, and plug $u$ into the original port. The matrix $M$ has nonzero trace, so $\tr(M^j)\ne0$ for some $j\ge2$ by Vandermonde. Join $j$ copies in a ring, leaving two $u$ slots free. Expanding the other unaries gives $X\in J$ with $B(u,Xu)=\tr(M^j)\ne0$.

Every $A$-invariant subspace of $U$ is therefore nondegenerate and has invariant orthogonal complement. Thus $A$ is semisimple and $E$ is central self-adjoint. The same test forces $E|_U=I$. Following a free end shows $EV=JV\subseteq W$. Conversely for any branching label $F$ with one output and opposite diagram $D$, $FD$ lies in $J$ or has image in $U$. Hence $(I-E)FD=0$. Nondegenerate pairing gives $EF=F$. Binary invariance yields $W=EV$. Apply Lemma~\ref{lem:sumclosed} and take trace.
\end{proof}

\begin{proof}[Proof of Theorem~\ref{th:traceinduction}(i)]
On a closed representative Lemma~\ref{lem:active} attains the bound. In active closed models $E=I$, so Lemma~\ref{lem:branchideal} recovers cycles $\tau(we)$ and circles $\tau(e)$. Apply Theorem~\ref{th:orbit}. Isometry descends by algebraic equations.
\end{proof}

\subsection{Separating the summands}

\begin{prop}[Sliding operators]\label{prop:slidealg}
A self-adjoint operator slides if acting on any one argument of a label gives the same result \cite{HLYZ}. On active models the common sliders form a commutative unital algebra $\mathcal D_{\rm sl}$ given by linear equations. A nonscalar gives a nonzero sliding nilpotent or a proper orthogonal sum.
\end{prop}
\begin{proof}
On three distinct branching ports
\[
 D_i E_i f = D_i E_j f = E_j D_k f
           = D_k E_i f = E_i D_i f .
\]
Hence the commutator kills $W_0$, then $\mathcal B_0W_0=V$ since sliders commute with binary labels and adjoints. Products now slide. Subtract the sole eigenvalue or take primary projectors. Sliding a projector kills all mixed coefficients.
\end{proof}

\begin{proof}[Proof of Theorem~\ref{th:traceinduction}(ii)]
Orthogonal summands correspond to orthogonal idempotents resolving the sliding identity. The primitive ones are unique by local decomposition \cite{Webb} and give active closed summands by Lemma~\ref{lem:sumclosed}. Compute them by primary decomposition and isometry tests. Connected values add. Use (iii) with $c_i=m_i$ for recovery.
\end{proof}

\begin{proof}[Proof of Theorem~\ref{th:traceinduction}(iii)]
Take one copy per type. The stabilizer permutes primitive summands and hence fixes each. Their projections $P_i$ belong to the full binary span by Theorem~\ref{th:fixer}. In fact $P_iJ\subseteq J$. Each connected branching binary diagram contains a cycle. Insert $P_i$ there to select the summand. Even a pair of disconnected unary terms attaches to the same connected remainder.

Since $I\in J$, write $P_i=\sum_j a_{ij}X(C_j)$ on at most $\sum_i(\dim V_i)^2$ connected branching diagrams. Insert them on a cycle edge of connected branching $\Gamma$. For $F=\sum_i c_iZ_{z_i}^+$ this gives
\begin{equation}\label{eq:tracequery}
                     \sum_j a_{ij} F(\Gamma[C_j])
                            = c_i Z_{z_i}^+(\Gamma).
\end{equation}
Divide for nonzero coefficients and multiply answers over components. Each type has a nonzero value by (i), so the formula also proves independence.
\end{proof}

\subsection{Domain reduction by a singular matrix}\label{sec:rankdrop}

A low-rank wire transmits fewer states across one cut. For domain induction we need a replacement preserving every branching value. Example~\ref{ex:twoplanes} separates the two requirements.

On equality edges write $M=XY^\T$ with $X,Y\in K^{d\times r}$ of rank $0<r<d$. Then
\begin{equation}\label{eq:rankedge}
       x^\T M y=\sum_{i=1}^r (X^\T x)_i(Y^\T y)_i .
\end{equation}
Apply $X^\T$ or $Y^\T$ to the ports of ordinary signatures $\G$ and join opposite types. Replacing $X,Y$ by $XC,YC^{-\T}$ changes only coordinates. Write $\G_H$ for uniform compression by $H^\T$.

\begin{theorem}[One matrix]\label{th:rankedge}
For jointly query-available $M$, oriented compression with all port patterns reduces to the original problem and has an equivalent ordinary realization on $2r$ states. Each jointly available symmetric $S=HH^\T$ of rank $s>0$ gives $\Hol_s(\G_H)\lT\Hol_d(\F)$. In particular
\begin{align}
 \rank(MM^\T)
  &=r-\dim\big(\im M^\T\cap(\im M^\T)^\perp\big),\label{eq:gramrank}\\
 \rank(M^\T M)
  &=r-\dim\big(\im M\cap(\im M)^\perp\big).\nonumber
\end{align}
Both ranks lie in $[\max(0,2r-d),r]$.
\end{theorem}
\begin{proof}
Expand \eqref{eq:rankedge}. For ordinary realization put opposite types in the two halves of $\matt{0&I_r\\I_r&0}$. Reject equal types and use Lemma~\ref{lem:gauge}. Symmetric rank $s$ gives $HH^\T$ by congruence to $I_s\oplus0$ over a fixed extension. Restrict $M$ to $\im M^\T$ and use $\ker M=(\im M^\T)^\perp$ of dimension $d-r$. Transpose for the other bound.
\end{proof}

Both Gram ranks are $r$ over $\R$. Over $\C$ both can vanish at rank one.

For arities at least two put $\eta(T)=e(T+\Jac(A))\in\widehat J$ on the connected algebra. Call $T$ transparent if arbitrary insertions in either orientation preserve branching values. On a cycle edge exposing $X$ the change is $\tr((T-I)X)$.

\begin{theorem}[Minimum rank]\label{th:minrank}
(i) Transparency is equivalent to either test
\begin{equation}\label{eq:transptest}
         \tr(TX)=\tr X\quad(X\in J),\qquad
         \eta(T)=e .
\end{equation}
(ii) Minimum rank is $d_+$, attained by a symmetric idempotent $P\in J$. For $d_+>0$ factor $P=HH^\T$, $H^\T H=I$, giving
\begin{equation}\label{eq:rankreturn}
          \Hol_d(z)\eT\Hol_{d_+}(z_H)
\end{equation}
on identical branching graphs, with cycles treated separately.

(iii) Let $M\in A$ be singular of rank $r>0$ and $d_+>0$. Then $\eta(M)$ is invertible iff some $p(M)$ with $p(0)=0$ is transparent, equivalently iff on a basis $X_i$ of $J$ one can solve
\begin{equation}\label{eq:powertest}
       \sum_{j=1}^d c_j\tr(M^j X_i)=\tr X_i\qquad\text{for every }i .
\end{equation}
The stable projector $Q$ then gives transparent $QQ^\T=HH^\T$ and the same equivalence with $d_+\le s=\rank(QQ^\T)\le\rank M^d\le r$ states.
\end{theorem}
\begin{proof}
Evaluating diagrams at a closed representative gives an algebra surjection since linear relations persist by equivariance. Its kernel is $\Jac(A)$ by trace preservation and Lemmas~\ref{lem:trace} and~\ref{lem:active}. Thus $\eta$ acts on the active space. Closing against $J$ forces (i) by nondegeneracy. Conversely both orientations act as identity there, including on bridges. Expand insertions to transfer equality back. Rank cannot rise at the limit, giving the lower bound.

For any $M$ the stable projector $Q$ lies in $\Span(M,\ldots,M^d)$ by primary decomposition. If $\eta(M)$ is invertible, $M^dQ=M^d$ implies $\eta(Q)=e$, solving the system. Conversely factor $\eta(M)$ from the polynomial identity. Both $Q,QQ^\T$ are transparent. For minimum rank apply this to a symmetrized lift of $e$ in $J$ by \eqref{eq:tracealgorithm}. The symmetric projector has rank $\tau(e)$. Absorb the factors of each symmetric replacement at the ports.
\end{proof}

For ordinary $M$ use Theorem~\ref{th:projector} to adjoin the stable projector. Adjoin available maps outside $A$ before testing.

\begin{theorem}[Synchronous sums]\label{th:split}
For $V=\perp_i V_i$ and simultaneous sums $f_\lambda=\sum_i f_{\lambda i}$ with $f_{\lambda i}\in V_i^{\otimes k_\lambda}$ at positive arities, let $\Pi_i$ evaluate the restrictions. Then
\[
                     \Hol_{V,B}(\F)\eT\bigoplus_i\Pi_i .
\]
On cyclic components $r$ fixed tests at one edge recover all summands, for trace pairing rank $r\le\sum_i(\dim V_i)^2$ on connected binary transfers.
\end{theorem}
\begin{proof}
Connected values add. For recovery evaluate trees directly. Cutting a cycle edge leaves a connected block diagonal $X$. Query $\tr(XY_j)$ on a connected basis from Theorem~\ref{th:span}. Each block trace kills the radical by Lemma~\ref{lem:trace}, so $r$ independent rows suffice.
\end{proof}

\subsection{Computing the minimum rank}\label{sec:routes}\label{sec:descentgroup}\label{sec:rankalgorithm}

Include singular transfers by setting
\[
 \Sigma_t=\cl_{\Mat_{d^t}}\{cW: W\text{ an ordinary transfer},\ c\in K\},
 \qquad\Sigma=\Sigma_1.
\]
Then $\mh_t\subseteq\Sigma_t\subseteq A_t$.

\begin{lemma}[Persistence]\label{lem:allcone}
Adjoining finitely many points of $\Sigma_t$ preserves all closed boundary cones. Membership is equivalent to $P^{\otimes n}$ lying in the span of simultaneous ordinary powers for every $n\ge1$. Stable projections, partial inverses and extreme chain terms of elements remain in the cone.
\end{lemma}
\begin{proof}
Use polynomial substitution as in Corollary~\ref{cor:coneaction}. Homogeneous equations are the annihilators of the stated spans. The replacements in Theorem~\ref{th:projector} belong to the cone because the same interpolation works on every homogeneous polynomial.
\end{proof}

\begin{theorem}[Minimum rank by simple blocks]\label{th:finitedescent}
On a closed even representative let $A=\prod_i A_i$ be the binary algebra. For every simple block one can compute and attain
\[
 r_i=\min\{\rank T:T\in\Sigma,\ T_i\ne0\},\qquad
 r=\min_i r_i .
\]
All the witnesses can be adjoined together by interpolation. They can be taken idempotent. Thus $r$ is also the least positive rank obtainable by ordinary diagrams and successive word interpolations. An infinite-order unit gives $r\le\lfloor d/2\rfloor$.

For a minimizing $E=XY^\T$ of rank $r$, $Y^\T X=I_r$, the nonzero directions
\[
       \Gamma_E=\{[Y^\T W X]: W\in\Sigma,\ Y^\T W X\ne0\}
\]
form a computable finite group. All four lists $[U^\T W V]$, $U,V\in\{X,Y\}$, are finite and every nonzero member is invertible. A nonzero symmetric member for $Y,Y$ gives an ordinary compression on $r$ states with finite binary group. Otherwise use oriented compression.
\end{theorem}
\begin{proof}
By Theorem~\ref{th:fixer}, $A$ is semisimple. Compute its blocks by solving for matrix units. Fix $i$ and start with $E=I$. Given $E=XY^\T$ with $E_i\ne0$ and $Y^\T X=I_s$, seek a singular $D=Y^\T W X$ for which $(XDY^\T)_i\ne0$.

For ordinary $W$ over the alphabet enlarged by $E$, these compressions form a monoid since multiplication inserts $E$. Compute the matrix closure $L$ of its scaled invertible elements by Theorem~\ref{th:unit}, pulling polynomial tests back along $W\mapsto Y^\T W X$. First test by Theorem~\ref{th:identity} whether every compression belongs to
\[
                  L\ \cup\ \{D:(XDY^\T)_i=0\}.
\]
Any counterexample is singular and keeps block $i$. If the test passes, it suffices to search $L$ by elimination for such a matrix. In that case Theorem~\ref{th:wordspan} realizes $XDY^\T$ by inserting $E$ between letters and at both ends.

For $T=XDY^\T$ choose an ordinary $C$ with $\tr(T_i C_i)\ne0$ using the span of ordinary maps. Since $ET=T$, cyclicity gives $\tr((TCE)_i)=\tr(T_iC_i)$. Thus $TCE$ has a nonzero eigenvalue in block $i$. Its stable projector is our new $E$, still meeting $i$ and of rank at most $\rank D<s$. Theorem~\ref{th:projector} and Lemma~\ref{lem:allcone} keep the construction in $\Sigma$.

When the search fails, the tested union is closed and covers the compressions of $\Sigma$. For $T\in\Sigma$ with $T_i\ne0$, simplicity and bilinearity give ordinary $U,V$ with $(EUTVE)_i\ne0$. Thus $EUTVE$ is invertible on $\im E$ and $\rank T\ge s$. This proves minimality. Take the least answer over all blocks. The bound for infinite order follows from Theorem~\ref{th:projector}.

At the global minimum the corner $E\Sigma E$ is closed, since inside $\Sigma$ it is given by $T=ETE$. In coordinates $D=Y^\T T X$ every nonzero matrix in it is invertible. On each irreducible component of its projectivization, every $D_{ab}^r/\det D$ is a regular function and hence constant \cite{MFK}. Scaling to determinant one leaves only finitely many choices for every entry. Thus $\Gamma_E$ is finite. It contains the identity and is closed under multiplication, so inverses are powers. Enumerate ordinary compressions until Corollary~\ref{cor:identity} certifies the list. Density ensures termination.

One connector now suffices. For two rank-$r$ idempotents $E,F\in\Sigma$, choose $0\ne L\in E\Sigma F$ if possible. Choose ordinary $C'$ with $\tr(LC')\ne0$. Then $N=FC'E$ has $LN\ne0$, so $N(LN)^{-1}$ inverts $L$ between the two images and lies in $F\Sigma E$. Here we use a power for the inverse on $\im E$. Thus the nonzero directions of $E\Sigma F$ are precisely the translates $[U L]$ for $[U]$ in the group at $E$, since any connector can be composed with $L^{-1}$.

Take $F=E^\T$. The two mixed corners have coordinates $Y^\T W Y$ and $X^\T W X$ and vanish together. A diagram basis finds one connector if it exists. Transposition supplies the group at $F$. If $Y^\T W Y=RR^\T$ is nonsingular, then $EWE^\T=(XR)(XR)^\T$ is available. Absorb $XR$ at each end. The new binaries are wires or $R^\T(X^\T W'X)R$, giving a finite group.
\end{proof}

\phantomsection\label{sec:leastcorner}

The support of a matrix lists its nonzero simple blocks. Call a nonzero idempotent $E\in\Sigma$ terminal if the nonzero directions of $E\Sigma E$ form a finite group on its image.

\begin{theorem}[Comparison of minimum images]\label{th:minideal}
Every globally minimizing idempotent is terminal. Every $T\in\Sigma$ meeting the support of a terminal $E$ has rank at least $\rank E$. Terminal supports are disjoint or equal, with conjugate groups and equal ranks in the latter case. For simple $A$ there is just one group up to conjugacy, irreducible if $A=\End V$. These conclusions and Theorem~\ref{th:finitedescent} hold at any fixed width.
\end{theorem}
\begin{proof}
As above some ordinary $U,W$ give $EUTWE\ne0$, proving the rank bound. Applying it both ways gives equal ranks for terminal $E,F$ sharing a block. Simplicity gives $0\ne L\in E\Sigma F$. The same trace argument in Theorem~\ref{th:finitedescent} inverts $L$ since the ranks agree and the corner is a group up to scale. Thus $LL^{-1}=E$ and $L^{-1}L=F$, giving equal supports and conjugate groups. For full $A$ the group spans $EAE=\End(\im E)$. At width $t$ use Theorem~\ref{th:fixer} on $V^{\otimes t}$.
\end{proof}

\begin{cor}[From rank one to odd arity]\label{cor:oddexit}
Fix an odd width $t$ on a closed even representative. The cone $\Sigma_t$ contains a rank-one map if and only if an attainable product of two $t$-ary factors has a nonzero joint closed use. In that case one may adjoin both factors by Turing equivalence. At $t=1$ this is the decidable exit $r=1$. An ordinary rank-one binary before closure suffices if some return has nonzero trace.
\end{cor}
\begin{proof}
Theorems~\ref{th:finitedescent} and~\ref{th:minideal} produce a rank-one idempotent by interpolation. It has trace one. Conversely the product flattens to rank one and word closures stay in $\Sigma_t$. By Theorem~\ref{th:fixer} the idempotent is a polynomial equivariant value, so adjoining it gives a closed graph over the orbit. Apply Theorem~\ref{th:saturation}. In passing to a closed orbit the rank minors still vanish and the specified trace persists.
\end{proof}

When $A=\End V$, cap $t-1$ positions on each side in pairs. Lemma~\ref{lem:oddcontraction} and multilinearity give two nonzero unaries, so rank one already occurs at width one.

\subsection{Domain induction through a minimum image}\label{sec:cutstate}

For any minimum-rank $B=UV^\T$, put $C_M=V^\T M U$. Then
\[
 BMB=U C_M V^\T,\qquad C_M C_N=C_{MBN},\qquad
 C_M=0\ \text{or}\ C_M\in\GL_r .
\]
If every $BMB$ vanishes then $(ABA)^2=0$. Every closed use vanishes by Lemma~\ref{lem:trace}, a case excluded on a closed representative. Otherwise the stable projector of $BM$ for $C_M\ne0$ has image $\im B$. To reduce the domain we must transmit an entire edge through this image.

Take an available rank-$r$ map $L=PQ^\T$ with $P,Q:K^r\to V$, using $P=Q$ for symmetric $L$. In a diagram over $\F\cup\{L\}$ cap $\ell$ ends by $P^\T$, leaving $b$ ordinary ends, to get $U:V^{\otimes b}\to(K^r)^{\otimes\ell}$. On another diagram use $Q^\T$ to get $W$ of the same size. A \emph{full return} means
\begin{equation}\label{eq:cutreturn}
                  N=W^\T U\quad\text{is invertible},\qquad b\ge1 .
\end{equation}

\begin{theorem}[A return through several smaller wires]\label{th:cutreturn}
One can decide \eqref{eq:cutreturn} with $\ell$ unrestricted. Two ordinary ends on each side suffice. A full return gives Turing equivalence to an ordinary problem on $r$ states for symmetric $L$, or a bipartite problem on $r$ states in general. For minimum-rank $L\in\Sigma$ on a closed even model the nonzero endomorphisms of the smaller wire form a finite group up to scale in either construction.
\end{theorem}
\begin{proof}
Double the diagram if $b$ is odd. Pair off $b-2$ ordinary ends on each side in the same pattern, giving a linear map $\Phi$ with $\Phi(I)=d^{(b-2)/2}I_{d^2}$. Capping $N$ itself may lose rank. On two states take $N=I_4\otimes X\otimes I_2$, with $X$ interchanging the states. Capping the last two wires gives $\Phi(N)=(\tr X)I_4=0$, yet $\Phi(N^2)=2I_4$.

In general $I$ lies in the Zariski closure of the positive powers of $N$ by Lemma~\ref{lem:wordfamilies}. Since $\det\Phi(I)\ne0$, this polynomial cannot vanish on all those powers. Chain the corresponding number of copies and keep the first cut.

For two ends, use red and blue copies of $V$ with separate copies of each label. Only an extra ordered copy of $L$ joins red to blue. Test the determinant at two red and two blue free ends by Theorem~\ref{th:identity}. Cutting every change of colour gives exactly the two required diagrams, with no bound on $\ell$.

To use the return, first group odd vertices in pairs, replacing each pair of labels by their tensor product. Every vertex now has even degree. Run one extra wire alongside each edge and pair its extra ends locally. They give $c$ disjoint circles. Encode each pair of wires by $U$ at both ends and join the encodings through
\[
        D=W N^{-\T}N^{-1} W^\T,\qquad
        U^\T D U=N^\T N^{-\T}N^{-1}N=I_{d^2}.
\]
Divide by $d^c$. Conversely put the encoded vertices on one side and $D$ on the other. Expanding both sides inserts $P Q^\T=L$ on every small wire. Theorem~\ref{th:wordspan} supplies the inverses. With $P=Q$ arbitrary joins work.

Expand a small endomorphism other than a wire as $Q^\T M P$ with $M\in\Sigma$ by Lemma~\ref{lem:allcone}. Since $P(Q^\T M P)Q^\T=LML\in\Sigma$, the cone argument in Theorem~\ref{th:finitedescent} gives finitely many nonzero directions, all invertible. They form a group with the wire. Transpose for the opposite orientation.
\end{proof}

For example let $V=(K^r)^{\otimes3}$ with $r>1$ and let $Hx=x\otimes r^{-1/2}\sum_i e_i\otimes e_i$. Supply $L=HH^\T$ and the four-port tensor sending $x\otimes y\otimes z$ to $Hx\otimes Hy\otimes Hz$. Capping the three outputs by $H^\T$ gives the identity on three small wires. The reverse diagram returns it. Every binary diagram pairs six individual indices. At least one pair runs between the two ends since each has three indices. Thus $r$ is minimal, even in the cone since only finitely many pairings occur. The original branching dimension is still $r^3$ by the full first support and reality. One small wire could not have sufficed.

\begin{example}[Two planes and a hard interaction]\label{ex:twoplanes}
On $(s,t)\in\{0,1\}^2$ use $A=\diag(1,1,2,2)$, $\eq4$ and
\[
 H(x,x',y,y')=\one[x=x']\one[y=y']\,W_{s(x),s(y)},
 \qquad W=\matt{2&1\\1&2}.
\]
Join equalities, keeping the two pairs of $H$ separate. With $c$ components each second bit is free once, giving $2^c$. The first bits have unary $(1,2)$ and interaction $W$. Any such CSP is realized by cycles through the variable occurrences. This gives hardness by Theorem~\ref{th:hidden}.

Two free ends lie in the same equality component by parity. Simultaneous reversal of its second bit forces a scalar on each plane. The two plane projectors interpolate from $A$, so the minimum rank is two. Each restriction reduces to equality and scalars.

Even arbitrarily many links through a fixed plane cannot give \eqref{eq:cutreturn}. If a component at an input reaches a link, its first bit is prescribed and a whole column vanishes. Otherwise simultaneously flipping the second bits at the inputs leaves the map unchanged. Thus colours can interact even when neither plane transmits the whole space.
\end{example}

\subsection{Separation by dimension}

\begin{lemma}[Separation by dimension]\label{lem:dimensions}
Let $f\ne0$ have positions of dimensions $a_i>1$ and let $r(S)$ be its flattening rank on $S$. Suppose
\[
           r(S+i)/r(S)\in\{a_i,a_i^{-1}\}\qquad(i\notin S).
\]
Write $I_a=\{i:a_i=a\}$. Then $f=\bigotimes_a f_a$, up to reordering, with $f_a$ on $I_a$. Every $I_a$ has even size. The same assertion holds over any field.
\end{lemma}
\begin{proof}
For $i,j\notin S$ of different dimensions the number
\[
       \frac{r(S+i+j)r(S)}{r(S+i)r(S+j)}
\]
belongs to both $\{1,a_i^2,a_i^{-2}\}$ and $\{1,a_j^2,a_j^{-2}\}$, hence is one. The change on adding $i$ therefore ignores all other dimensions. Multiplying changes gives $r(S)=\prod_a r(S\cap I_a)$. At the full set the product is one. Every $r(I_a)$ is a positive integer, hence one, giving the factorization. Within $I_a$ the factors $a$ and $a^{-1}$ must occur equally often.
\end{proof}

The factors can be read from one nonzero entry. Fix the other positions to that entry, take the resulting slices, and divide their product by the entry to the power one less than the number of slices. In a closed network with equal dimensions at the ends of each edge, the edges of any given dimension now form an even subgraph. This assertion applies after a direct sum has been fixed. Summing over the direct sums still requires the original shared indices.

\section{Finite projective groups}\label{sec:groupreduction}

\subsection{Jordan's theorem and transposition}\label{sec:jordan}\label{sec:jordantranspose}

For a closed even model $r=d$ characterizes row \tagcase{F0}. Theorem~\ref{th:finitedescent} gives finitely many invertible lines, ordinary by density. Conversely their union with zero is closed.

Use the finite lift
\[
       1\longrightarrow\mu_d I\longrightarrow
       L=\{g\in\SL_d(K):[g]\in G\}\longrightarrow G\longrightarrow1 .
\]

\begin{theorem}[Jordan, with bounds as in {\cite{CollinsJordan}}]\label{th:jordan}
Every finite subgroup of $\GL_d(\C)$ has an abelian normal subgroup of index at most a computable $J(d)$ independent of the group.
\end{theorem}

On a minimum image the same bound uses $r$ in place of $d$ and transpose can exchange dual images. On the full space it preserves $L$.

\begin{theorem}[Reduction to character spaces]\label{th:jordantranspose}
The lift $L$ has a transpose-stable abelian normal subgroup $A_0$ containing $\mu_d I$ with $[L:A_0]\le J(d)^2$. Its nonempty character spaces $V_\chi$ are permuted by $L$. The edge form pairs $V_\chi$ perfectly with $V_{\chi^\vee}$ and annihilates the other pairs, where $\chi^\vee(a)=\chi(a^\T)$. One complex orthogonal change makes $L$ unitary.
\end{theorem}
\begin{proof}
Put $\theta(g)=g^{-\T}$. Adjoin the scalar kernel to a Jordan subgroup $N$. The automorphism $\theta$ of $L$ has square one, so $A_0=N\cap\theta(N)$ works. Conjugation sends $\chi$ to $\chi\circ\operatorname{Ad}_{g^{-1}}$. Moving $a$ across a wire gives the pairing assertion, equivalently
\[
       P_\chi=|A_0|^{-1}\sum_{a\in A_0}\chi(a)^{-1}a,
       \qquad P_\chi^\T=P_{\chi^\vee}.
\]

Average a positive Hermitian form $H$ over $L$. By $\theta$, $\bar H^{-1}$ is invariant too. The equation $C H^{-1} C=\bar H^{-1}$ has a unique positive solution by conjugating with $H^{-1/2}$ and taking a square root. Uniqueness makes $C$ invariant and equal to $\bar C^{-1}$, another solution. Thus $C^\T C=I$ and $\sqrt C$ conjugates $L$ orthogonally into the unitary group.
\end{proof}

Compute a largest such $A_0$ over $K$, keeping ties. One character gives $|G|\le J(d)^2$. Character lines give a monomial action. Each orbit spans an invariant space. Separate evaluation requires a compatible split of higher tensors (Theorem~\ref{th:split}). Repeated use of $P_\chi$ requires a reduction such as Theorem~\ref{th:wordspan}.

\phantomsection\label{sec:chargemultiplicity}

For $m_\chi=\dim V_\chi$, allowing zero, maps $V_\psi\to V_\chi$ have character $\chi/\psi$. Thus
\[
    \dim\End(V)_\lambda=\sum_\psi m_{\lambda\psi}m_\psi.
\]
At $\lambda=1$ each multiplicity space contributes its full matrix algebra.

\begin{theorem}[Contraction along a character orbit]\label{th:charcaps}
In the unitary equality frame leave two positions of an ordinary even tensor free. Cap all remaining pairs by fixed elements of $L$ except for one cap $a\in A_0$. Let $M_\chi$ be the answer with that cap replaced linearly by $P_\chi$. For every character $\lambda$, both matrices
\[
       \sum_{\chi/\psi=\lambda} M_\chi M_\psi^*,
       \qquad
       \sum_{\chi/\psi=\lambda} M_\psi^* M_\chi
\]
are scalar. In particular, suppose every nonidentity quotient of two distinct contributing characters occurs just once as an ordered quotient. If one contributing matrix is singular, all are a common positive multiple of partial isometries with mutually orthogonal initial spaces and mutually orthogonal final spaces, each family spanning $V$.
\end{theorem}
\begin{proof}
For every $a$ the ordinary answer up to scale is $M(a)=\sum_\chi\chi(a)M_\chi$. It is zero or proportional to a unitary. Compare coefficients in $M(a)M(a)^*$ and $M(a)^*M(a)$. For a singular term the two mixed products with any other term are singular scalars, hence zero. This excludes invertible terms. Thus all mixed products vanish. The two sums of squares are $cI$ for the same $c>0$ by trace. Restrict to each image and each initial space.
\end{proof}

\begin{proof}[Proof of Theorem~\ref{main:group}]
The group and finiteness assertions follow from Theorems~\ref{th:finitedescent}, \ref{th:jordantranspose}, \ref{th:arityfinite} and~\ref{th:onechild}. For an irreducible action in the unitary frame, leave $i,j$ of an ordinary $f$ free and cap the other $2s$ positions in pairs by independent uniform $g\in L$. For the answer $M$ and the flattening $F_i$ at $i$, matrix coefficient orthogonality \cite{Serre} gives
\[
  \mathbb E\,g_{ab}\overline{g_{ce}}=\delta_{ac}\delta_{be}/d,
  \qquad \mathbb E\,MM^*=d^{-s}F_i F_i^*.
\]
Each $MM^*$ is scalar. Taking traces gives $F_i F_i^*=\|f\|^2 I/d$.
\end{proof}

In particular no nonzero tensor can have a singleton factor. For reducible actions Theorem~\ref{th:prescribe} gives both complexities on the same multiplicity spaces.

\subsection{Finiteness at a fixed arity}\label{sec:fixedarity}
Each time we close a pair, the two-wire spectrum will bound the possible changes of squared norm. To measure them we use adjoints and the marginal $HH^*/\|f\|^2$ on the rows of a flattening $H$ of $f$.

\begin{lemma}[Adjoints from balance]\label{lem:balancedpowers}
Give wire type $e$ dual ends $V_e,V_e^\vee$. For each nonzero label $f$ and position $a$ let $\rho_{f,a}$ be its trace-one marginal, transposed at a dual end. Suppose positive weights $w_f$ satisfy, for each type,
\[
  \sum_{f,a:\, V_e}w_f\,\delta_{\rho_{f,a}}
        =\sum_{f,a:\, V_e^\vee}w_f\,\delta_{\rho_{f,a}}.
\]
Then the Zariski closures of scalar multiples of ordinary directed diagrams contain their adjoints, with the end types reversed.
\end{lemma}
\begin{proof}
Normalize the labels. For $j\ge1$ group positions in $\sqrt{w_f}\,f^{\boxtimes j}$. Opposite marginal sums agree since each term contributes $w_f\rho_{f,a}^{\otimes j}$. Thus the tuple minimizes norm under the product of general linear groups \cite{KN}.

If $ke^H$ fixes this minimum $v$ with $k$ unitary and $H$ Hermitian, convexity makes $\|e^{tH}v\|^2$ constant on $[0,1]$. Differentiating twice gives $Hv=0$. Both factors fix $v$, so the stabilizer is adjoint-closed and fixes the dual adjoints. By Theorem~\ref{th:fixer} these lie in the directed diagram span. By \eqref{eq:replica} each diagram is a scaled $j$th tensor power. Thus degree-$j$ homogeneous identities persist on adjoint labels. Vary $j$ and contract.
\end{proof}

\begin{theorem}[Finiteness from two wires]\label{th:arityfinite}
Suppose the alphabet is closed and its nonzero ordinary binaries form a finite group up to scale. The following conditions are equivalent.
\begin{enumerate}
\item Each arity has finitely many ordinary directions.
\item Arity four has finitely many ordinary directions.
\item Every two-wire transfer has only roots of unity as ratios of nonzero eigenvalues.
\end{enumerate}
\end{theorem}
\begin{proof}
The first condition implies the second. Taking powers of a two-wire transfer proves the third from the second. Assume the third. Let $e$ be the exponent of the binary group and choose $m$ by Proposition~\ref{prop:spectralcut} at width two. Thus on one and two wires respectively we have
\[
                  M^e\in\C I,\qquad L_m(T)=0 .
\]

Fix a nonzero $f$ in the scaled ordinary output closure at arity $k>0$. By Theorem~\ref{th:fixer} ordinary caps give coordinates $f^\T g$ on the diagram span. We will bound their ratios. Choose a cap with $f^\T g\ne0$ and give each join a separate type. Minimize $\|u\|^2+\|v\|^2$ in the orbit closure of $(f,g)$ under paired changes $C_i,C_i^{-\T}$. The contraction stays $u^\T v=f^\T g$.

Stationarity equates opposite marginals and norms, so Lemma~\ref{lem:balancedpowers} applies. The two identities persist on the directed cones of $u,v$ since substitution of $f$ preserves polynomial identities and paired changes act by similarity on returns.

Start with $u\otimes v$ and close one pair at a time. All intermediate tensors are nonzero since the final contraction is. Each normalized single marginal is a positive one-wire return, hence $I/d$ by the first identity. The next pair has marginal $P/s$ for an orthogonal projection of rank $s$, since $L_m=0$ equates its positive eigenvalues. Put $\Phi=\sum_a e_a\otimes e_a$. Closing this pair multiplies the squared norm by $\|P\Phi\|^2/s$.

Now $P\Phi$ reshapes to a nonzero one-wire return. Its product with its adjoint is scalar, so it reshapes to $\alpha U$ for a unitary $U$. Since $\Phi^*P\Phi=\|P\Phi\|^2$, we have $\alpha\tr U=d|\alpha|^2$ and hence
\[
                    \frac{\|P\Phi\|^2}{s}=\frac{|\tr U|^2}{ds}.
\]
This number ranges over a fixed finite set since $U^e$ is scalar.

The initial norm also separates. Let $c(h)$ be the infimum of the norm under independent special linear changes at the positions of $h$. The determinant scalars in $C_i$ and $C_i^{-\T}$ cancel in the tensor product. Thus $u\otimes v$ belongs to the special linear orbit closure of $f\otimes g$. Its uniform single marginals certify minimum norm \cite{KN}. The two sets of positions vary independently, giving
\[
             0<\|u\|\|v\|=c(f\otimes g)=c(f)c(g).
\]

Fix a basis of caps. Multiplying the closing factors gives finitely many values of $|f^\T g|/(c(f)c(g))$ for each cap $g$. In a ratio of cap coordinates $c(f)$ cancels. The ratio thus has finitely many moduli, and its image is constructible by Chevalley's theorem \cite{Humphreys}. An infinite image would be cofinite in $K$. Hence the ratios determine only finitely many directions, proving (i). Proposition~\ref{prop:spectralcut} decides (iii) and Theorem~\ref{th:identity} certifies an enumeration at fixed arity.
\end{proof}

\subsection{Restriction to one summand}\label{sec:onerestriction}

\begin{theorem}[Restriction to one summand]\label{th:onechild}
Let $z$ be a closed even model in row \tagcase{F0} with at least one nonzero branching label. Let $y$ be any nonempty orthogonal sum of its active summands, counting copies. Write $G_z,G_y$ for the ordinary projective binary groups. Restriction gives a surjection $\pi:G_z\to G_y$. Put $h=|\ker\pi|$.
\begin{enumerate}
\item At each positive even arity $k$, restriction maps the nonzero connected directions onto those of $y$. Each fibre has size at most $h^{\dim\Lsp_k(z)}$.
\item Finiteness at every fixed arity is equivalent for $z$ and $y$. If it fails, one connected four-port diagram has infinitely many projective powers in every active summand. Its tensor is indecomposable in each of them.
\item For scalar multiples of connected binary outputs $X$, the restriction $X|_y$ determines $\tr X$ if and only if $h=1$. In this case $\Hol(z)\eT\Hol(y)$. Some choice of at most $1+\lfloor\log_2 |G_z|\rfloor$ summands always suffices, and this bound is sharp.
\end{enumerate}
\end{theorem}
\begin{proof}
The branching ideal is nonzero by Lemma~\ref{lem:active}. It contains an invertible transfer and hence the identity. The active summands in Theorem~\ref{th:traceinduction} therefore fill the space. A connected diagram uses one summand at a time. By parity both ends of a binary lie in the same component. Dropping detached scalars gives the surjection.

For (i) choose an ordinary cap basis $g$ of $\Lsp_k(z)$ without detached components. Join $f$ to $g$ except at the first position, obtaining
\[
             M_g(f)_{ab}=\sum_{x\in D^{k-1}} f(a,x)g(b,x),
          \qquad \tr M_g(f)=f^\T g.
\]
Every component of $g$ has at least two ends and meets $f$. Thus $M_g(f)$ is connected and restricts to $M_{g|_y}(f|_y)$. Its traces over the basis determine $f$ by Theorem~\ref{th:fixer}. For $f\ne0$ some $M_g(f)$ is invertible, so $f|_y\ne0$. The same wiring lifts every connected diagram on $y$.

Normalize the lifts to the same restriction. Each zero restricted matrix forces zero upstairs. Each nonzero one admits at most $h$ lines and fixes their scales. Multiply over the basis.

For (ii) use (i) on each component since fixed arity allows finitely many partitions. On failure Theorem~\ref{th:arityfinite} gives a two-wire transfer with infinitely many projective powers. Its four ends are connected, since products of pairs stay paired or vanish under wiring and have finitely many directions by Corollary~\ref{cor:not}. All powers stay connected, so (i) preserves infinitude in every summand. This excludes dimension one and pairing there. Corollary~\ref{cor:not} excludes singleton factors.

For (iii), if $h=1$, $X|_y$ determines $X$ as above. Cut a cycle edge of a connected branching graph and recover $X|_y$ by closing against a binary cap basis on $y$ (Theorem~\ref{th:fixer}). Return $\tr X$. Evaluate cycles directly. Theorem~\ref{th:traceinduction} gives the reverse reduction.

Conversely scale a connected representative $X$ of a nonidentity kernel element to agree with $I$ on $y$. Some power of $X$ is scalar, hence $I$. Its eigenvalues are roots of unity and $X$ is diagonalizable, so $\tr X=d$ would force $X=I$.

Start with one summand. Adding a summand where $X$ differs from $I$ at least halves the kernel. For sharpness take $\eq4$ and all diagonal sign matrices on $d$ states. Each state is a summand. Connected binaries propagate one state, so $|G_z|=2^{d-1}$. Omitting any state hides its sign change.
\end{proof}

For the original alphabet use the nonzero lists of values against ordinary caps up to scale as in \eqref{eq:qsp}. Pair odd labels and take a closed representative $z$. In even arities these lists give exactly the directions of $z$ by Lemma~\ref{lem:odd} and Theorem~\ref{th:fixer}. For odd $f$ the list of $f\otimes f$ on product caps recovers the original direction by ratios in one nonzero row.

At full minimum rank, Proposition~\ref{prop:spectralcut} and Theorems~\ref{th:arityfinite} and~\ref{th:onechild} allow the two-wire test on a smallest active summand. Without one only paths and cycles remain. An infinite family of powers lifts to $\F$ by splitting paired vertices. For a closed alphabet the lists distinguish all ordinary directions.

\section{Applications to counting complexity}\label{sec:known}

Ternary equality lets a variable occur any number of times. Four-ary equality allows any even number. We use the first observation for odd signatures and the second for finite directions.

\subsection{Equality and counting CSP}\label{sec:literature}\label{sec:base}

In $\CSP_D^{(b)}$ each variable degree, counting repetitions, is a multiple of $b$. Write $\CSP_D$ for $b=1$.

\begin{theorem}[Equality transfers,
\cite{CCbook,CHL12,Lin21}]\label{th:copy} With equality edges,
\begin{align*}
 \Hol(\F\cup\{\eq3\})&\eT\CSP_D(\F),\\
 \Hol(\F\cup\{\eq4\})&\eT\CSP_D^{(2)}(\F).
\end{align*}
Both conclusions hold for a query-available copy of the indicated arity. The copies used here have value one on constant words and zero elsewhere.
\end{theorem}
\begin{proof}
Copy by trees. Degree two uses a wire, one a looped ternary, and each four-copy increases even degree by two. Consistent assignments extend uniquely. Conversely collapse equality components. Four-copy leaves even external degree by parity. Isolates and closed equality components give $d$.
\end{proof}

Apply the Cai--Chen criterion \cite[Sections 2--3]{CC} to tables $\mathcal W(\F)$ obtained by summing out variables of CSP instances. At arity at least two take the last variable as the column.

\emph{Block orthogonality.} Jointly purify each finite tuple by replacing free multiplicative generators by distinct primes, preserving roots of unity and clearing denominators per function. Nonzero rows have disjoint supports or proportional magnitudes. In the latter case require proportionality or Hermitian orthogonality on every magnitude level.

\emph{Type partition.} For each prefix list the proportionality classes of its nonzero extensions. Lists at equal length coincide or are disjoint.

\emph{Common Mal'tsev operation.} One coordinatewise $m$ with $m(x,y,y)=m(y,y,x)=x$ preserves every support and nonzero-row proportionality relation.

\begin{theorem}[Cai--Chen {\cite[Theorem 1, Lemmas 17--22]{CC}}]
\label{th:cc}
For finite complex algebraic languages these three tests imply $\FP$ for $\CSP_D$, with $\sharpP$-hardness otherwise.
\end{theorem}

\subsection{A dichotomy from an odd-arity signature}\label{sec:oddcycle}

Pair all but three ends of an odd signature to obtain $T$. Write $T_z=T(\cdot,\cdot,z)$, where $z$ is a formal argument. Suppose an ordinary unary $u$ makes $M=T_u$ invertible. Put $N_z=T_zM^{-1}$. By Theorem~\ref{th:wordspan} we can put $M^{-1}$ on every link of a triangle. Its remaining ends give the ternary tensor
\[
\begin{tikzpicture}[baseline=-.55ex,every node/.style={font=\small},line width=.45pt,
    linkarrow/.style={-{Stealth[length=1.45mm]}},edge label/.style={midway,fill=white,inner sep=1.3pt}]
  \foreach \n in {0,1,2}{
    \node[draw,circle,inner sep=2.25pt] (t\n) at (2.14*\n,0) {$T$};
    \draw (t\n.south) -- ++(0,-.39);
  }
  \draw[linkarrow] (t0.east) -- node[edge label] {$M^{-1}$} (t1.west);
  \draw[linkarrow] (t1.east) -- node[edge label] {$M^{-1}$} (t2.west);
  \draw[linkarrow,rounded corners=3pt] (t2.east) -- (4.98,0) -- (4.98,.69)
    -- node[edge label] {$M^{-1}$} (-.7,.69) -- (-.7,0) -- (t0.west);
\end{tikzpicture}
\qquad
\begin{aligned}
 S(x,y,z)&=\tr(N_xN_yN_z),\\
 x^\T H y&=\tr(N_xN_y)=S(x,y,u).
\end{aligned}
\]
Call a tensor $U$ a \emph{copy in three bases} if $U=\sum_i a_i\otimes b_i\otimes c_i$ with a basis in each position. The triangle $S$ can be a copy even when $T$ is not.

\begin{theorem}[Copying on a triangle]\label{th:oddcopy}
Let $T,u$ be ordinary. Suppose $M,H$ are invertible and $S$ is a copy in three bases. Then $\Hol_D(\F)$ is equivalent to a counting CSP on $D$ and has the dichotomy of Theorem~\ref{th:cc}. In this class, two noncommuting $N_z$ suffice for $\sharpP$-hardness.

These hypotheses include every copy $T$ in three bases with $M$ invertible. A single diagram for $T\otimes u$ suffices if the factors are real or the orthogonal orbit of $\F$ is closed. The tests are effective for prescribed $T,u$. For a prescribed copy $T$ one can also decide whether a suitable ordinary unary exists.
\end{theorem}
\begin{proof}
Since $N_u=I$, inserting $u$ in any slot of $S$ gives $H$. In a three-basis expression for $S$, invertibility makes every factor nonzero on $u$. Compare $S(x,y,u)$ and $S(x,u,y)$ coefficient by coefficient in the first basis. The last two factors of each term agree after normalization at $u$. Comparing the other slots gives
\[
 S=\sum_i\mu_i c_i^{\otimes3},\qquad
 c_i^\T u=1,\qquad H=C\diag(\mu_i)C^\T,\qquad C=(c_1,\ldots,c_d).
\]
Thus $S_z H^{-1}=C\diag(c_i^\T z)C^{-1}$. Joining $m$ triangles cyclically through $H^{-1}$ cancels the intervening bases and gives
\[
 E_m(z_1,\ldots,z_m)=\tr\!\left(\prod_{j=1}^m S_{z_j} H^{-1}\right)
                      =\sum_i\prod_{j=1}^m c_i^\T z_j .
\]
Theorem~\ref{th:wordspan} supplies $H^{-1}$ and then the inverse of $B=E_2=CC^\T$.

For $g_f=(C^{-1})^{\otimes k_f}f$ we obtain
\[
       \Hol_{d,K}(\F)\eT\CSP_D\bigl(\{g_f:f\in\F\}\cup\{C^\T C\}\bigr).
\]
Place $g_f$ at vertices and $C^\T C$ on edges. Conversely use $E_m$ at a degree-$m$ variable, using a loop for $m=1$. Attach original labels through $B^{-1}$ since $C^\T B^{-1}=C^{-1}$. A direct wire gives $C^\T C$. Isolates contribute $d$. If we start with $T\otimes u$, Theorem~\ref{main:odd} supplies both factors under the stated hypotheses.

For the hardness assertion put $p_i=C^{-\T}e_i$ and $R_i=C^{-1}N_{p_i}C$. We claim that for $R(x,y,i)=(R_i)_{xy}$,
\[
       \CSP_D(\{R,\overline R\})\lT\CSP_D(\{R\})\lT\Hol_D(\F).
\]
The first reduction repeats just the constraints marked for conjugation and applies Lemma~\ref{lem:repetition} below. For the second, connect $T$ to the three variable gadgets through $B^{-1},M^{-1},B^{-1}$ in that order. On labels $x,y,i$ this gives $p_x^\T T_{p_i}M^{-1}Ce_y$. Since $\sum_i p_i=u$, the two- and three-cycle formulas give
\[
  \sum_i R_i=I,\qquad \tr(R_iR_j)=\mu_i\delta_{ij},\qquad
  \tr R_i=\tr R_i^2=\tr R_i^3=\mu_i .
\]

Sum $R(x,y,i)\overline{R(x,y,j)}$ over $x,y$ to get $G_{ij}=\tr(R_iR_j^*)$. This Gram matrix is positive definite by the independence of the $R_i$. Multiplying by the same table with reversed indices gives $(|G_{ij}|^2)_{i,j}$. If $G_{ij}\ne0$ for $i\ne j$, rows $i,j$ overlap and their principal minor is positive by strict Cauchy--Schwarz. They violate block orthogonality, giving hardness by Theorem~\ref{th:cc}.

Suppose instead that $G$ is diagonal. Then $\|R_i\|_F^2=\sum_j G_{ij}=\tr R_i=\tr R_i^2$, so $\|R_i-R_i^*\|_F^2=0$. Each $R_i$ has an eigenvalue at least one, since its real eigenvalues satisfy $\sum\lambda^2(1-\lambda)=0$ and $R_i\ne0$. The total $\sum_i\tr R_i^2=d$ leaves exactly one eigenvalue $1$ per matrix and all others zero. The $R_i$ are mutually orthogonal rank-one projections. As the $p_i$ form a basis, all $N_z$ commute.

We give the slice test of Koiran \cite[Theorems~29--30]{KoiranSlices} in trace form. For $T$ check commutation of the $N_z$ and invertibility of $H$. Indeed, a three-basis expression gives $N_z=P\diag(c_i^\T z)P^{-1}$ after normalization at $u$. Conversely, simultaneously triangularize commuting slices. Their diagonal forms $c_i^\T z$ give $H=CC^\T$, hence a basis. A linear combination separating them has simple spectrum, so all slices are diagonal in its eigenbasis $P$. Multiplying back by $M$ gives the three bases $P,(P^{-1}M)^\T,C$. In particular $S=\sum_i c_i^{\otimes3}$. For $S$ check commutation of $S_zH^{-1}$ and nonsingularity of their trace pairing. For a fixed copy $T$ use Theorem~\ref{th:identity} on $\det T_u$ to find an ordinary unary or certify failure.
\end{proof}

Sometimes one can use the original $T$ at every vertex of the cycle. Let $A$ be the algebra generated by the $N_z$. If their commutators lie in $\Jac(A)$, then the simple factors of the natural module are one-dimensional. In a composition basis all $N_z$ are upper triangular. This is the trace criterion for triangularization \cite{RadjaviTrace}, tested by Lemma~\ref{lem:trace}. Again $H=CC^\T$ and $S=\sum_i c_i^{\otimes3}$, so invertibility of $H$ suffices. In this case $\tr(N_{z_1}\cdots N_{z_m})=E_m(z_1,\ldots,z_m)$.

For $d\ge3$ take $T_z=\diag(z)+(z_1-z_2)P$ with $P=E_{13}$ for $d=3$ and a cyclic shift for $d\ge4$. Closing two ends gives the all-ones unary and $M=I$. In a product of at most three slices every term containing $P$ has zero diagonal, so $H=I$ and the triangle is equality. Yet $[N_{e_1},N_{e_3}]\ne0$, giving hardness. For $d\ge4$ the slices cannot even be triangularized together. Their $d$-cycle has $\tr(N_{e_1}^d)=1+d$, while the triangle gives $E_d(e_1,\ldots,e_1)=1$.

For $\sum_{i=1}^d\lambda_i v_i^{\otimes(2s+1)}$ with $s\ge1$, nonzero weights and $v_i^\T v_j=\one[i=j]$, closing $s-1$ pairs gives $T$ and closing $s$ gives $u$. The slice has eigenvalues $\lambda_i^2$ and the CSP edge has weights $\lambda_i^{-2}$. All other input labels may be arbitrary.

Take $T=v_+^{\otimes3}+v_-^{\otimes3}$ from Section~\ref{sec:oddternary} and $u=(1,0)^\T$. Every unary over $T$ alone vanishes. The slice with $u$ is $\diag(1,-1)/\sqrt2$. From two copies of $T\otimes u$ join either the unary or the ternary positions to get $T\otimes T$ or $2u\otimes u$. These supply all pairs in Lemma~\ref{lem:odd}.

\subsection{Repetition and four-ary equality}

Repeating a constraint on the same variables raises its entries to a common power. We use this to remove phases here and to recover conjugates in Section~\ref{sec:real}.

\begin{lemma}[Repetition, following {\cite[Lemmas~1, 2 and 7]{CC}}]\label{lem:repetition}
Let $a,b$ be fixed lists of algebraic numbers of the same length. Extend a multiplicative map $\chi$ on the group generated by the nonzero $b_i$ by $\chi(0)=0$. For any polynomial $P$ of degree at most $n$, the values $P((a_i b_i^j)_i)$ at the first polynomially many positive integers $j$ determine $P((a_i\chi(b_i))_i)$. For fixed algebraic images under $\chi$ the conversion has polynomial cost in $n$ and the bit size of the values over a fixed number field.
\end{lemma}
\begin{proof}
Group monomials by the product $\lambda$ of their $b_i$ factors. Nonzero products, including $1$, give polynomially many terms $c_\lambda\lambda^j$ by counting multiplicities. Recover $c_\lambda$ by Vandermonde interpolation starting at $j=1$ and return $\sum c_\lambda\chi(\lambda)$. Products and determinants have polynomial bit length.
\end{proof}

\phantomsection\label{sec:copyflat}

\begin{theorem}[Four-port equality and finite directions]\label{th:copyflat}
Suppose $\eq4$ is ordinary up to scale and every ordinary diagonal binary $B$ satisfies $B^e\in K I$ for a common $e\ge1$. Then
\[
 \Hol(\F)\ \text{is}\quad
 \begin{cases}
     \text{in }\FP &\text{if every fixed arity has finitely many directions},\\
     \sharpP\text{-hard} &\text{otherwise}.
 \end{cases}
\]
Given the equality gadget, one can decide the diagonal hypothesis and which alternative holds under it. In row \tagcase{F0} the hypothesis is automatic and, after pairing odd labels, every active summand has the same verdict as the original problem. The two-wire spectrum on any one summand decides it.
\end{theorem}
\begin{proof}
Adjoin $\eq4$. Let $\mathcal W_2$ consist of the tables obtained by summing out variables of even-degree CSP instances. The retained variables still have even degree. We may multiply with shared variables, identify variables and sum over them, using fresh hidden variables in each copy \cite[Theorem~3]{Lin21}. Call a table \emph{flat} if ratios of nonzero entries are roots of unity.

\emph{Finiteness.} Even equality trees expose a table in $\mathcal W_2$ and all its entrywise powers with two ends per retained variable. Finitely many directions force flatness. Conversely the entrywise square of any ordinary output belongs to $\mathcal W_2$ by identifying corresponding boundary variables of two copies. A looped $\eq4$ supplies bare wires. Thus flatness passes to all outputs. Normalizing a nonzero entry leaves finitely many choices at each arity since a number field has finitely many roots of unity.

\emph{Algorithm.} Suppose all tables are flat. Take $m\ge2$ killing the roots of unity in the field. For $f(x,t)\in\mathcal W_2$, entrywise powers $f^{m-1},f^m$ give $\bar f$ and its support indicator up to scale. For either table the Gram matrix
\[
               R(x,y)=\sum_t f(x,t)\overline{f(y,t)}
\]
is flat with equal nonzero diagonals. By equality in Cauchy--Schwarz, nonorthogonal rows are proportional. For indicators this makes intersecting supports identical. Purification only rescales flat tables, giving block orthogonality.

Thus $\operatorname{supp}R$ for $f$ relates proportional nonzero rows. Both required relations have indicators in $\mathcal W_2$ up to scale. Products, $\eq4(x,x,y,y)$ and summing witnesses followed by taking support give conjunction, equality and existential quantification. The same Gram argument with tuple columns gives rectangularity across every split.

Project $\operatorname{supp}R$ onto a prefix of $x$ and all of $y$. Fibres are unions of whole row classes, identical or disjoint by rectangularity. This gives type partition.

For a common Mal'tsev operation impose preservation on triples of tuples, taking the operation entries as variables \cite{DRrect}. Finitely many constraints suffice since there are finitely many operations. Project onto the lists indexed by $(a,b,b)$ and $(b,b,a)$, copying overlaps by equality. For $A=(a)_{a,b}$ and $B=(b)_{a,b}$ the three projections give $(A,B),(B,B),(B,A)$. Rectangularity supplies $(A,A)$. Apply \cite[Theorem~3]{Lin21} and Theorem~\ref{th:copy}.

\emph{Hardness.} For nonflat $f\in\mathcal W_2$ send torsion in its group of nonzero entries to one and a free basis to distinct primes. Keep zeros. The resulting nonnegative $g$ has two distinct positive values. Since each $f^{\circ j}$ expands into an even-degree instance, Lemma~\ref{lem:repetition} on the partition polynomial gives $\CSP_D(g)\lT\Hol(\F)$.

Expose a unary marginal $U$ twice. The diagonal hypothesis gives $U_a^e=U_b^e$ on every $f^{\circ j}$. Interpolation transfers the identity to $g$, making every unary marginal constant by nonnegativity.

Choose a marginal $M(x,t)$ over $g$ of least arity with two distinct positive values. Its arity is at least two and all columns have equal positive sum. If $M$ had block rank one, overlapping columns would be identical. Each nonzero row would then have just one positive value, equal to
\[
                  \frac{\sum_t M(x,t)^2}{\sum_t M(x,t)} .
\]
Both sums are marginals of smaller arity, constant on their common support. This contradicts the choice of $M$. Thus $\CSP_D(M)$ is hard by Cai--Chen \cite[Lemma~4]{CC}, and every occurrence of $M$ expands into its defining instance over $g$.

\emph{Recognition.} Compute $m$ as in Proposition~\ref{prop:spectralcut}. Since $\eq4$ extracts the diagonal, test $B_{aa}^m=B_{bb}^m$ on all binaries. For two entries $u=f(x),v=f(y)$ of $f\in\mathcal W_2$ identify positions with the same pair $(x_i,y_i)$. Both entries survive and degrees stay even. Exposing each variable twice detects any failure of $uv(u^m-v^m)=0$ within arity $2d^2$. Conversely flatness implies this identity on all outputs. Apply Theorem~\ref{th:identity}.

\emph{One summand.} In \tagcase{F0} use the group exponent. Odd pairing keeps $\eq4$ and preserves evaluation and finiteness by Lemma~\ref{lem:odd} and tensor squares. The real tensor $\eq4$ has closed orbit and finite stabilizer, since its two-position flattening has diagonal image and hence the stabilizer permutes coordinate lines. Every limit tuple therefore has finite stabilizer, excluding a smaller boundary orbit.

A summand projection moves between legs of $\eq4$. Fixing the last two legs to $i,i$ shows that it commutes with every $E_{ii}$, so it selects a subset of states. Each summand inherits equality on that subset. Theorems~\ref{th:onechild} and~\ref{th:arityfinite} put all summands in \tagcase{F0} with the same finiteness verdict. Apply the dichotomy above.
\end{proof}

The diagonal hypothesis matters. With $\eq4$ and $\diag(1,2)$ there are infinitely many binary directions, yet each component has only two constant assignments. With $\eq4$ and $F_{I+J}$ the paired paths may also meet at equality vertices. By parity the two free ends still have the same colour and symmetry still forces scalar binaries. The two-wire spectrum detects hardness.

\section{Generalized Pauli bases}\label{sec:basis}

Capping pairs reads basis coefficients. Changing the pairing tests factorization \cite[Section 4.2]{Zhou}. With $\eq4$, following individual lines also tests complexity.

\subsection{Changes of pairing}\label{sec:boolcaps}

On bits take the determinant-one representatives
\[
 I,\qquad X=i\matt{0&1\\1&0},\qquad
 Y=\matt{0&1\\-1&0},\qquad Z=i\matt{1&0\\0&-1}.
\]

The same lines have real representatives $I,-iX,-Y,-iZ$.

In any dimension take a matrix basis $L_i$ with duals under $\tr(U^\T V)$. For an ordered matching $m$ write $L_{\mathbf i}^m$ for the product of its pair tensors. Then
\begin{equation}\label{eq:basiscoordinate}
 f=\sum_{\mathbf i} c_m(\mathbf i)L_{\mathbf i}^m,\qquad
 c_m(\mathbf i)=\left\langle (L^\vee)_{\mathbf i}^m,f\right\rangle .
\end{equation}
The transition entries $\langle(L^\vee)_{\mathbf j}^{m'},L_{\mathbf i}^m\rangle$ are products of traces around alternating cycles, transposing backward factors. For general forms use Lemma~\ref{lem:gauge}.

\begin{lemma}[Reading and recovering lines]\label{lem:linefibres}
If dual caps are ordinary up to scale and every nonzero ordinary binary occupies a basis line, each axis-parallel fibre of every ordinary coefficient array has at most one nonzero entry. At four ports these weighted partial permutations have rank equal to support size. From a subspace $B=\Span\{L_i\otimes R_i\}\subset X\otimes Y$ with $L_i$ a basis and $R_i$ independent one can recover the lines $KL_i$.
\end{lemma}
\begin{proof}
Cap every fixed pair. The remaining binary reads the fibre. For recovery solve $(D\otimes I)B\subseteq B$. Independence says exactly $DL_i\in KL_i$. Take common eigenlines of this full diagonal algebra.
\end{proof}

With caps spanning only a transpose-stable subalgebra, its internal invisible part is the trace radical (Lemma~\ref{lem:trace}).

\phantomsection\label{sec:groupbasis}\label{sec:pairranks}

For $d>1$ a group basis would give $\Mat_d(K)$ a proper nonzero augmentation ideal. We allow scalar multipliers.

\begin{definition}[Projective group basis]\label{def:groupbasis}
Take order-$d^2$ $P\le\PGL_d(K)$ with spanning determinant-one lifts $L_g$, $L_e=I$. Then
\[
       L_gL_h=\alpha(g,h)L_{gh},\qquad
       \alpha(g,h)\in\mu_d,\qquad
       \alpha(g,h)\alpha(gh,k)=\alpha(h,k)\alpha(g,hk).
\]
For a complete binary table require transpose closure, or adjoint closure for general forms.
\end{definition}

\begin{prop}[Dual caps {\cite[Theorems 1 and 2]{Nice}}]\label{prop:groupbasis}
For such an embedding of order $d^2$, spanning, irreducibility and vanishing trace off identity are equivalent. Then $K^\alpha[P]\cong\Mat_d(K)$, $L_g^\vee=d^{-1}(L_g^{-1})^\T$ and abelian $P$ have form $C\times C$, $|C|=d$.
\end{prop}
\begin{proof}
Irreducibility gives the full matrix algebra and conversely. Left multiplication by $L_g$ for $g\ne e$ permutes basis lines freely, hence $d\tr L_g=0$. Conversely $\tr(L_g^{-1}L_h)=d\one[g=h]$ gives the basis and dual. For the abelian index theorem \cite{Nice} average a Hermitian form on the finite lift to use unitary coordinates.
\end{proof}

Clock and shift on $\Z/d$ give such a basis. On four states their group $C_4^2$ differs from the field construction $C_2^4$.

\begin{prop}[Pair ranks]\label{prop:paulipair}
Suppose the nonzero binary directions are exactly a transpose-closed projective group basis, $d\ge2$. Each finest factor of a nonzero ordinary even output is even and ordinary up to scale. Pair rank counts the distinct labels occurring there in any matching containing it. Thus rank one removes a pair and a single term in some matching characterizes pairing products. For support sets $S_m,S_{m'}$ on $2k$ ports with $c$ alternating cycles including common edges,
\[
                  |S_m|\,|S_{m'}|\ge d^{2(k-c)} .
\]
At four ports the three cut ranks have pairwise products at least $d^2$. Paired ranks are $(1,d^2,d^2)$ up to order. Genuine outputs have at least two terms in each partial permutation.
\end{prop}
\begin{proof}
Spanning caps on an odd split would expose a rank-one binary. Cap even complements to expose factors. Nonempty coefficient rows have disjoint supports by Lemma~\ref{lem:linefibres}. Each alternating trace has modulus zero or $d$ by Proposition~\ref{prop:groupbasis}. Including $d^{-k}$ from dual caps gives $\|c_{m'}\|_\infty\le d^{c-k}|S_m|\|c_m\|_\infty$. Multiply by the reverse bound. One basis term attains equality since each cycle leaves one label forced by projective identity.
\end{proof}

Removing all pairs gives a cycle algorithm with scalar corrections from transpose and multiplication. Equality $\eq4$ has ranks $(d,d,d)$, also sharp.

\subsection{Field translations and characters}

For $a,b\in D=\Fq$ let $\psi(x)=\exp(2\pi i\Tr_{D/\Fp}(x)/p)$ and write
\[
 X_a e_x=e_{x+a},\qquad Z_b e_x=\psi(bx)e_x,\qquad W_{a,b}=X_a Z_b .
\]
For these Weyl matrices \cite{GAE,Zhu}, multiplication and character orthogonality give
\begin{align}
 W_{a,b} W_{c,e}&=\psi(bc)W_{a+c,b+e},&
 W_{a,b}^\T&=\psi(-ab)W_{-a,b},\label{eq:weylproduct}\\
 \tr(W_{a,b}^\T W_{c,e})&=q\,\mathbf1[a=c,\ b=-e],&
 W_{a,b}^\vee&=q^{-1}W_{a,-b}.\label{eq:weyldual}
\end{align}
Thus $\mathcal W_q\simeq(D,+)^2$ is a transpose-closed projective basis with ordinary dual directions.

For odd $p$ take one $b$ from each nonzero pair $\{b,-b\}$ and form
\[
 C_{a,b}=\frac{W_{a,b}+W_{a,-b}}{\sqrt2},\qquad
 S_{a,b}=\frac{W_{a,b}-W_{a,-b}}{i\sqrt2}.
\]
Together with $X_a$ these have squared norm $q$ and are orthogonal by \eqref{eq:weyldual}. Divide by $q$ for duals. Transpose reverses $a$ and rotates by $\psi(-ab)$. Multiplication adds translations and uses frequencies $b\pm e$ by \eqref{eq:weylproduct}, including zero. On three states shift $I,\sqrt2\diag(1,-1/2,-1/2),\sqrt{3/2}\diag(0,1,-1)$ to obtain nine real coordinates.

\begin{prop}[A family with exactly the prescribed binary group]\label{prop:weyleq}
Supply all Weyl directions and any collection of even equalities on $\Fq$. The ordinary nonzero binary directions are precisely $\mathcal W_q$ and evaluation is in $\FP$. With four-port equality the column is \tagcase{Q}.
\end{prop}
\begin{proof}
Propagate a root $x$ as $x+c$ throughout each component. Reject conflicts. Weights multiply to $\gamma\psi(bx)$, summing to zero or $q\gamma$. Binary ends share a component by parity and give exactly a Weyl line. Every proper rank of $\eq4$ is $q$.
\end{proof}

With $\diag(I_r,-I_{d-r})$ and $\eq4$ alone, $0<r<d$, the same proof gives normal $C_2$ in \tagcase{F0,Q}. A component with $j$ signs gives $r+(-1)^j(d-r)$.

\subsection{Counting CSP and two-wire returns}

Let each $h\in\mathcal H$ transform under simultaneous translation by a character $\chi_h$. Double each variable as in Theorem~\ref{th:copyflat}, writing
\[
 h^{[2]}(x_1,y_1,\ldots,x_k,y_k)
       =h(x_1,\ldots,x_k)\prod_{j=1}^k\mathbf1[x_j=y_j].
\]
Let $\mathcal X$ denote shift graphs, $\Psi$ unary characters and $\F_\mathcal H$ consist of Weyl binaries, $\eq4$ and all $h^{[2]}$.

\begin{theorem}[Weyl group and CSP]\label{th:weylcsp}
The binary directions are exactly $\mathcal W_q$, spanning all matrices, the column is \tagcase{Q}, and
\[
       \Hol(\F_\mathcal H)\eT
              \CSP_D(\mathcal H\cup\mathcal X\cup\Psi).
\]
This family is in $\FP$ if every fixed arity has finitely many directions and $\sharpP$-hard otherwise. Both alternatives occur for every $q$.
\end{theorem}
\begin{proof}
Split each doubled label into equality pairs carrying the joint weight $h$. By Proposition~\ref{prop:weyleq} each consistent component has one free root. The two ends share a component and differ by a shift. Translating all roots multiplies weights by a character, so after summing the other roots the remaining weight is proportional to that character. This gives precisely the Weyl lines, spanning by \eqref{eq:weyldual}.

Collapse equalities and replace each binary by a shift and a character. Conversely use doubled $h$, diagonal characters and two copies of each shift indicator. Degrees double with unchanged weights. Apply Theorems~\ref{th:copy} and~\ref{th:copyflat}. For the two cases take $\mathcal H$ empty (Proposition~\ref{prop:weyleq}) or take $1+\one[x=y]$ (Theorem~\ref{th:hidden}).
\end{proof}

Any fixed CSP reduces this way. Replace $g(x_1,\ldots,x_k)$ by $g(x_1-r,\ldots,x_k-r)$ with shared variable $r$ and divide by $q$.


\begin{lemma}[Returns to a binary direction]\label{lem:paulireturn}
Suppose the nonzero binary directions are exactly the basis lines $L_i$. All ratios of nonzero eigenvalues are torsion for every ordinary two-wire transfer if and only if, for every such $A$, the ratios of its nonzero returns $r_i(A)=\langle L_i^\vee,A L_i\rangle$ are torsion.
\end{lemma}
\begin{proof}
Each column maps to zero or one basis line. Nonzero returns are eigenvalues. For $u=(d^2)!$, $A^u$ has image on cycles and acts diagonally there, so each nonzero $\lambda^u$ is a return.
\end{proof}

In Theorem~\ref{th:weylcsp} this reduces the complexity test to
\[
        r_i(A)r_j(A)\bigl(r_i(A)^m-r_j(A)^m\bigr)=0
                 \qquad\text{for all ordinary }A\text{ and all }i,j.
\]
Use the exponent in Proposition~\ref{prop:spectralcut} and Theorem~\ref{th:identity}.

\subsection{Quadratic phases and difference weights}
The tractable difference weights below give character sums on affine supports. The same method evaluates quadratic phases.

\begin{definition}[Quadratic phase]\label{def:phase}
For finite abelian $A$, $\mathcal A(A)$ contains zero and
\[
   f(c+x)=\lambda\phi(x)\quad(x\in L),\qquad
   f=0\text{ off }c+L,\qquad
   L\le A^k,\quad \lambda\ne0,\quad \phi(0)=1,
\]
with bicharacter $B_\phi(x,y)=\phi(x+y)/(\phi(x)\phi(y))$. Equivalently all third multiplicative differences equal one, $\Delta_u\Delta_v\Delta_w\phi=1$ where $\Delta_u\phi(x)=\phi(x+u)/\phi(x)$. Indeed constant second differences give a bicharacter by splitting translations.
\end{definition}

For cyclic generators $v_j$ of orders $n_j$ in a decomposition of $L$, set $a_j=\phi(v_j),b_{ij}=B_\phi(v_i,v_j)$. Repeated addition gives
\begin{equation}\label{eq:phase}
 \phi\left(\sum_j x_j v_j\right)
   =\prod_j a_j^{x_j} b_{jj}^{\binom{x_j}2}
               \prod_{i<j} b_{ij}^{x_ix_j}.
\end{equation}
Thus $a_j^{n_j}b_{jj}^{\binom{n_j}2}=1$, $b_{ij}^{n_i}=b_{ij}^{n_j}=1$, bounding orders by twice the exponent. In prime-field coordinates this gives $\exp(2\pi i Q/p)$ for quadratic $Q$ at odd $p$, and the Boolean affine phase at $p=2$.

\begin{lemma}[Quadratic evaluation]\label{lem:gauss}
Holant and CSP for finite languages in $\mathcal A(A)$ are polynomial-time computable. This holds for a fixed finite list of groups over any field containing the values, of characteristic prime to twice each group order.
\end{lemma}
\begin{proof}
Use annihilator characters for supports. Smith form \cite{Cohen} gives inconsistency or one point and solution group $G$. Translate and save the weight there. For the resulting phase $\phi$ use character orthogonality if $B_\phi=1$. Otherwise multiply a generator to obtain $x$ such that $\chi=B_\phi(x,-)$ has prime order $\ell$. Set $H=\ker\chi$.

If $x\notin H$, multiply the sum on $H$ by $\sum_{0\le j<\ell}\phi(jx)$ using these coset representatives. Otherwise translation by $x$ on $r+H$ has multiplier $\phi(x)\chi(r)$. Only the coset of multiplier one contributes, if present. Translate and recurse there. With generator $u$ outside $H$, adjust others by $u$ into $H$ and replace $u$ by $\ell u$. One call per step, at most $\log_2|G|$ steps and bounded orders give polynomial bit cost. Restore all factors. Compare \cite{CCLL}.
\end{proof}

\begin{cor}[Nonnegative difference weights]\label{cor:weylreturns}
In Theorem~\ref{th:weylcsp} take $h(x,y)=g(x-y)$ with $g$ nonnegative. Evaluation is in $\FP$ if each $g$ is a scalar multiple of an additive coset indicator, and $\sharpP$-hard otherwise. The coset test is equivalent both to equal moduli of the nonzero Fourier coefficients of each $g$ and to torsion of all nonzero eigenvalue ratios at width two.
\end{cor}
\begin{proof}
The rows of $h$ are translates with equal sum. Block rank one makes overlapping rows identical. Thus every difference of support points is a period of $g$, giving the coset condition. Otherwise hardness follows from \cite[Lemma~3]{CC} and Theorem~\ref{th:weylcsp}.

For cosets every contraction sums a character on an affine space over $\Fp$, giving $\FP$ by Lemma~\ref{lem:gauss}. In $r_i(A)$ changing the Weyl caps varies only the right-hand sides and the character. Hence nonzero returns equal the same scalar times roots of unity by orthogonality on the common kernel. Apply Lemma~\ref{lem:paulireturn}.

Bending $h^{[2]}$ between its equal pairs gives eigenvalues $\widehat g(b)=\sum_tg(t)\psi(-bt)$ on the diagonal Weyl lines. Torsion forces equal nonzero moduli. Equality in $|\widehat g(b)|\le\widehat g(0)$ makes the character constant on the support, so Fourier inversion makes all support differences periods.
\end{proof}

\section{Realification and real weights}\label{sec:descent}\label{sec:real}

One bit selects the model or its conjugate. Which signs agree depends on the wiring. This construction comes from my September 2026 notes and October 2026 manuscript.

\subsection{Equivalence by realification}

Put $v_\pm=(1,\pm i)^\T/\sqrt2$, $B_d=I_d\otimes\diag(1,-1)$ and interleave the factors of the real tensor
\[
 \rho^{\R}_k(f)=f\otimes v_+^{\otimes k}+\bar f\otimes v_-^{\otimes k}.
\]
An ordinary wire pairs opposite signs since $v_\pm^\T v_\pm=0$, $v_+^\T v_-=1$. The matrix $B_d$ pairs equal signs.

\begin{theorem}[Realification with a single edge type]\label{th:real}
For any nonzero algebraic $\alpha$ put $H_\alpha=\{\rho_k^\R(\alpha f): f\in\F,\ k=k_f\}$, $D_\alpha=\rho_2^\R(\alpha I_d)$ and $\F^{\rm cc}=\F\cup\bar\F$. Then
\begin{align*}
 \Hol_{d,\alg}(\F)&\eT\Hol_{2d,\R}(B_d\mid H_\alpha),\\
 \Hol_{d,\alg}(\F^{\rm cc})&\eT\Hol_{2d,\R}(H_\alpha\cup\{B_d\})
             \eT\Hol_{2d,\R}(H_\alpha\cup\{B_d,D_\alpha\}).
\end{align*}
At $\alpha=1$ the trace rank of Theorem~\ref{th:split}, at most $2d^2$, bounds real queries per component. A suitable tag needs just one for the first and last real targets.
\end{theorem}
\begin{proof}
With $B_d$ on each edge the sign blocks are $\alpha\F\oplus\bar\alpha\bar\F$. Recover the first by Theorem~\ref{th:split} and divide out tags. Free placement allows $B_d$ on every leg of a vertex to exchange its blocks, giving the same argument for $\F^{\rm cc}$. Conversely cancel $B_d^2=I$. Each component gives a sign conflict or a conjugate pair of assignments, with $D_\alpha$ a tagged identity. Evaluate pure $B_d$ cycles directly.

Let $E$ be the real number field generated by $\sqrt2$ and the real and imaginary parts of all entries. Choose a prime $\ell\ge5$ with $\beta=\sqrt\ell\notin E$ and $\alpha=1+i\beta$. Prescribe signs with counts $a,b$. Break ties by inserting a positively tagged $D_\alpha$. For $z=x+iy$ the response is
\[
           2\Re(\alpha^a\bar\alpha^b z)=2ux-2\beta v y,
           \qquad \alpha^a\bar\alpha^b=u+i\beta v .
\]
Neither integer vanishes since $r=\alpha/\bar\alpha$ has $r+r^{-1}=-2+4/(1+\ell)$ rational nonintegral, excluding torsion. Read the $E$-coordinates in $1,\beta$ and divide by these $O(a+b)$-bit multipliers.
\end{proof}

\phantomsection\label{sec:conjcopy}

\begin{theorem}[Even copying permits local conjugation]\label{th:conjcopy}
For every finite algebraic language $\F$, $\CSP_D^{(2)}(\F^{\rm cc})\eT\CSP_D^{(2)}(\F)$. Hence $\Hol(\F^{\rm cc})\eT\Hol(\F)$ if $\eq4$ is query-available with equality edges.
\end{theorem}
\begin{proof}
Replace each marked conjugate by $2j+1$ copies of the original on the same variables. Degrees keep their parity. For entry $x$ use $a=x$, $b=x^2$ and $\chi(z)=|z|/z$ off zero in Lemma~\ref{lem:repetition}. Then $x\chi(x^2)=\bar x$. Apply Theorem~\ref{th:copy}.
\end{proof}

\begin{cor}[Free placement with four-port equality]\label{cor:realeq}
If $\eq4$ is query-available, all three real problems of Theorem~\ref{th:real} are Turing equivalent to $\Hol_d(\F)$.
\end{cor}
\begin{proof}
Apply Theorem~\ref{th:conjcopy} to the second line of Theorem~\ref{th:real}.
\end{proof}

\begin{example}[The role of conjugate closure]\label{ex:ccbar}
Put $h=F_{I+J}$ from Theorem~\ref{th:hidden} on a Boolean plane. On an orthogonal plane take $u=(1,i)^\T$. Use the two labels $u$ and $u\otimes h$. Every closed graph with a label vanishes since $u$ meets data or itself. In the conjugate closure, contracting $\bar u$ against the first position recovers $2h$. Thus the signed target is easy and free placement hard.
\end{example}

\subsection{Real projections}\label{sec:realvalues}\label{sec:realdescent}

For a real matrix $M$, $\rank(M^\T M)=\rank M$. Let $\Sigma(\R)$ denote the real algebraic points.

\begin{theorem}[Real rank descent]\label{th:realdescent}
For real algebraic labels with Euclidean pairing one can adjoin by real queries a projection $P=XX^\T\in\Sigma(\R)$ with $X^\T X=I_r$, $r>0$ and
\begin{equation}\label{eq:realcorner}
 C=X^\T W X,\qquad C^\T C=\frac{\tr(C^\T C)}r I_r
                     \qquad(W\in\Sigma(\R)).
\end{equation}
Nonzero ordinary corner directions then form a projective orthogonal group, possibly infinite as for a rotation with cosine $3/5$. A rank-$s$ witness gives $r\le s$ for $s>0$. An invertible witness with unequal singular values gives $2r\le d$. For a simple real transfer algebra $r$ is minimal in $\Sigma(\R)\setminus\{0\}$. At rank one the unit vector is query-available.
\end{theorem}
\begin{proof}
Start at $I$, testing the given witness first, then \eqref{eq:realcorner} by Theorem~\ref{th:identity}. On failure take
\[
       H=PW^\T PWP=X(C^\T C)X^\T,\qquad
       P'=\lim_{j\to\infty}(H/\lambda_{\max}(H))^j .
\]
The top projector lies in the scalar cone of powers, has rank at most $\rank C$ and strictly decreases $r$. Adjoin it by Theorem~\ref{th:wordspan}. For invertible $C$ take the smaller extreme projector using the supported inverse (Theorem~\ref{th:projector}). Iterate within $\Sigma$ by Lemma~\ref{lem:allcone}.

Density gives \eqref{eq:realcorner} at termination. Inserting $P$ gives multiplication and transposing gives projective inversion. Under simplicity every nonzero $T\in\Sigma(\R)$ generates the original span as an ideal. Thus $PUTVP\ne0$ for some ordinary $U,V$, giving $r\le\rank T$. At rank one apply Theorem~\ref{th:square} to $P=x\otimes x$.
\end{proof}

\subsection{The first failure of pairing}\label{sec:conjugate}\label{sec:arity}\label{sec:eightcode}

For a unit tensor $h$ with flattening $H_S$, joining $h$ to $\bar h$ outside $S$ gives $w_S=\operatorname{vec}\rho_S$, $\rho_S=H_SH_S^*$ \cite{GST}. Each site gives a pair $i,i'$.

\begin{theorem}[A sharp bound of eight]\label{th:arity}
For $k$-ary $g\notin\TT_d$ at most two copies each of $g,\bar g$ give a contraction outside $\TT_d$ on four, six or eight ports. Testing at most $k$ marginals finds one in polynomial time in the table size.
Thus $b\in\{4,6,8,\infty\}$ in Definition~\ref{def:upper} if conjugates of paired inputs are ordinary up to scale, or even limits in the Zariski closures of such outputs. Eight is attained by real labels in every dimension $d\ge2$.
\end{theorem}

\begin{lemma}[Pairing a positive operator]\label{lem:rhocut}
If each one- and two-site flattening in $S$ has rank above one and $w_S$ is paired, then $\rho_S=\bigotimes_{i\in S}\rho_i$.
\end{lemma}
\begin{proof}
Since $\im\rho_S=\im H_S$, a factor on one or two output sites would split them off $h$. Thus pairs cross, acting by a permutation and invertible local maps on $\bigotimes_i\im\rho_i$. Positivity there forbids moving $i$ to $j\ne i$. A nonzero product vector with factor $j$ orthogonal to the image of factor $i$ would have zero expectation. Take partial traces.
\end{proof}

\begin{proof}[Proof of Theorem~\ref{th:arity}]
Start at $g\otimes\bar g\notin\TT_d$. Trace out complete pairs while $w_S$ remains unpaired. One pass gives minimal $S$ since tracing preserves pairing. To test, normalize a nonzero entry to one. Rank-above-one two-site slices must form a matching. Check reconstruction from them and the remaining singleton slices.

Suppose $|S|>4$. A split along complete pairs would make both factors paired by partial traces. Thus no one or two sites in $S$ split off $g$. Nor can one or two ports split off $w_S$. Hermitian symmetry would split off their mirrors, hence their union by unique factorization of the multilinear polynomial.

Normalize $w_S$ and choose distinct complete pairs $I,J$. The marginal on $J$ is mixed. Capping $I$ makes it pure by Lemma~\ref{lem:rhocut} applied to $g$. Thus the joint marginal on $I,J$ is not a product. The same lemma applied to $w_S$ gives an unpaired eight-port vectorization.

For finite $b$ start with a failing paired input. Closedness of $\TT_d$ transfers the witness from the stated closure. For sharpness zero-extend the cube of Proposition~\ref{prop:cubecode}. Labelled components keep their states and bare wires remain paired.
\end{proof}

\begin{prop}[The affine cube]\label{prop:cubecode}
Over every $\FF_{2^a}$ a real language has exactly the Pauli binary directions, paired four- and six-port outputs and an indecomposable eight-port input.
\end{prop}
\begin{proof}
Bundle $a$ copies of \cite[Eq.~(8.1)]{SC20} by taking the indicator of all affine maps $\FF_2^3\to\FF_2^a$ on the eight sites. Supply shifts and signs. The one-bit code has dimension four, weights $0,4,8$, and is self-dual since products of affine functions sum to zero.

Equality followed by deleting sites $i,j$ preserves self-duality. Dot products lose equal terms and dimension drops once, upon deletion if $e_i+e_j$ belongs to the code, upon restriction otherwise. This works also for Hermitian duality. Translations give cosets of the same code on each bit or inconsistency. Signs sum on fibres to zero or a sign times kernel size.

A self-dual binary code of positive length at most six splits off a pair. Even weights give the all-ones word, hence weight two by complementation if necessary. Orthogonality splits that pair. All bits therefore use one matching with Pauli factors. Splitting the cube would split its one-bit projection into self-dual blocks by dimension, forcing weight two. Affine elimination computes closed values.
\end{proof}

\section{Open problems}\label{sec:open}

\begin{problem}[Odd arity at fixed dimension]\label{op:odd}
Theorem~\ref{th:cubicuniversal} doubles the data space to enforce bipartiteness. How small a space permits the encoding with vanishing unaries? For the first nonzero odd space in Theorem~\ref{th:fixer}, determine which stabilizers admit the triangle of Theorem~\ref{th:oddcopy} after adjoining one unary orbit.
\end{problem}

\begin{problem}[Recovery from a minimum image]\label{op:rank}
Can several minimum images recover an edge by bounded joint substitutions when the single-image test of Theorem~\ref{th:cutreturn} fails? Formula~\eqref{eq:tracequery} separates orthogonal sums. Example~\ref{ex:twoplanes} requires the reconstruction to preserve weights between images.
\end{problem}

\begin{problem}[Lifts of a direction]\label{op:list}
Theorem~\ref{th:onechild} gives exactly $h$ lifts at two ports and at most $h^{\dim\Lsp_k(z)}$ at $k$ ports. Can one bound the exponent in terms of $k$ alone? The character equations in Theorem~\ref{th:charcaps} couple the cap readings, with repeated character quotients the first obstacle.
\end{problem}

\bibliographystyle{plain}
{\small\raggedright
\let\originalthebibliography\thebibliography
\renewcommand{\thebibliography}[1]{\originalthebibliography{#1}\setlength{\itemsep}{2pt}\addcontentsline{toc}{section}{References}}
\bibliography{references}}
\end{document}